\documentclass[11pt]{amsart}
\usepackage{amsmath,amssymb,amsthm}
\usepackage[margin=2.6cm]{geometry}
\usepackage[hidelinks]{hyperref}

\newtheorem{theorem}{Theorem}[section]
\newtheorem{proposition}[theorem]{Proposition}
\newtheorem{lemma}[theorem]{Lemma}
\newtheorem{corollary}[theorem]{Corollary}
\newtheorem*{theoremA}{Theorem A}
\theoremstyle{definition}
\newtheorem{definition}[theorem]{Definition}

\theoremstyle{remark}
\newtheorem{remark}[theorem]{Remark}
\numberwithin{equation}{section}

\newcommand{\C}{\mathbb{C}}
\newcommand{\Z}{\mathbb{Z}}
\newcommand{\PP}{\mathbb{P}}
\newcommand{\cQ}{\mathcal{Q}}
\newcommand{\cA}{\mathcal{A}}
\newcommand{\id}{\mathrm{id}}
\DeclareMathOperator{\disc}{disc}
\DeclareMathOperator{\tr}{tr}

\begin{document}

\title[Marked two-valued groups and elliptic $R$-matrices]{Torsion points of spectral curves,\\ marked two-valued groups and elliptic $R$-matrices}

\author{Victor M. Buchstaber}
\address{Steklov Mathematical Institute of the Russian Academy of Sciences, Moscow, Russia;
Steklov International Mathematical Center, Moscow, Russia;
Centre of Integrable Systems, P.\,G.~Demidov Yaroslavl State University, Yaroslavl, Russia}
\email{buchstab@mi-ras.ru}

\begin{abstract}
A three-dimensional Frobenius manifold carries a family of spectral two-valued groups: at a point $p$ this is the two-valued group $E_p/\{\pm1\}$ of the spectral curve $E_p\colon w^2=\det(\lambda-L_{e_2})$, written as a specialisation of the universal symmetric $2$-algebraic two-valued group. We show that for Dubrovin's polynomial potentials of types $B_3$ and $H_3$ this two-valued group has a distinguished element of order two, respectively three, whose spectral coordinate $\lambda$ is a polynomial in the flat coordinates, while for $A_3$ there is no such element, even a rational one. In suitable coordinates the three spectral curves are the classical normal forms of elliptic curves with no marked point, with a marked point of order two and with a marked point of order three. Hence the flat coordinates are generators of the rings of modular forms for $SL_2(\Z)$, $\Gamma_0(2)$ and $\Gamma_1(3)$. The maps that forget the marked point of the spectral curve are coverings of degrees $3$ and $8$ with monodromy groups $SL_2(\mathbb F_2)$ and $SL_2(\mathbb F_3)$; forgetting only the marked element of the two-valued group gives in the second case a covering of degree $4$ with monodromy group $A_4$. The components of the discriminant correspond to the cusps. The cyclic isogenies defined by the marked points map the spectral curves of $B_3$ and $H_3$ to spectral curves of the same potentials; on the flat coordinates they act by explicit polynomial automorphisms which induce the Atkin--Lehner involutions $w_2$ and $w_3$. The marked spectral two-valued groups embed into the two-valued groups of the Kummer surfaces associated with double covers of the spectral elliptic curves by curves of genus two; for $H_3$, after the choice of a Weierstrass point, the image lies in a four-element two-valued subgroup that contains both two-element laws of $B_3$ and $H_3$. We also show that for the $N$-dimensional Baxter--Belavin $R$-matrix on the spectral curve, in particular for $N=3$, a normalised trace of the unitarity relation is a coordinate on $E_p/\{\pm1\}$ in which the two-valued group law is algebraic; in the trigonometric limit this law becomes the Cayley cubic $X^2+Y^2+Z^2-XYZ=4$.
\end{abstract}

\maketitle

\section{Introduction}

Two-valued groups were introduced by Buchstaber and Novikov in connection with characteristic classes and Adams operations in complex cobordism~\cite{BN1971}; their algebraic theory was developed in~\cite{B1975,B2006}. The basic example is the quotient $E/\{\pm1\}\simeq\PP^1$ of an elliptic curve, on which the addition of $E$ induces the two-valued product $q(P)*q(Q)=[q(P+Q),q(P-Q)]$. Symmetric $2$-algebraic two-valued groups are specialisations of a universal law $B_k$ with four coefficients $k=(k_2,k_4,k_6,k_8)$, and associativity is the single relation $4k_8-k_4^2+k_2k_6=0$~\cite{BK2026}; see also~\cite{BGR2024,BVG2022} for algebraic two-valued groups on $\PP^1$ and their classification.

In~\cite{BuPhD} we observed that this relation coincides with the three-dimensional WDVV equation for Dubrovin's normalised potential, and that at every point $p$ of a three-dimensional Frobenius manifold there is a two-valued group, the quotient $E_p/\{\pm1\}$ of the elliptic curve $E_p\colon w^2=\det(\lambda-L_{e_2})$, where $L_{e_2}$ is the operator of multiplication by $e_2$. We call it the \emph{spectral two-valued group} at $p$ and $E_p$ the \emph{spectral curve}. There we also constructed rational spectral-parameter solutions of the quantum Yang--Baxter equation (QYBE) from the tangent algebras, and showed that on the semisimple locus they are all gauge equivalent to one universal solution.

The main result of this paper is that, for Dubrovin's three polynomial potentials, the spectral two-valued group has a distinguished element of order two or three, and that this element comes from a classical level structure on the spectral curve.

\begin{theoremA}
Let $M_A$, $M_B$, $M_H$ be the three-dimensional polynomial Frobenius manifolds of types $A_3$, $B_3$, $H_3$~\cite{Dubrovin1996}, with flat coordinates $(t^1,x,y)$.
\begin{enumerate}
\item[\textup{(a)}] The spectral two-valued group of $M_B$ contains a distinguished element $u\ne e$ of order two, $u*u=[e,e]$, and that of $M_H$ a distinguished element of order three, $u*u=[e,u]$. They come from a point of order two, respectively three, of the spectral curve whose coordinate $\lambda$ is a polynomial in the flat coordinates. The spectral two-valued group of $M_A$ has no element $u\ne e$ of order two or three that depends rationally on the flat coordinates.
\item[\textup{(b)}] After a triangular polynomial change of the flat coordinates $(x,y)$, the spectral curves of $M_A$, $M_B$, $M_H$ are the classical universal families of elliptic curves with no marked point, with a marked point of order two ($\Gamma_0(2)$-structure) and with a marked point of order three ($\Gamma_1(3)$-structure). Hence, under the classical identification of the corresponding coefficient spaces with the spectra of rings of modular forms, $(x,y)$ become generators of the rings of modular forms of levels $1$, $\Gamma_0(2)$, $\Gamma_1(3)$, and the quasi-homogeneous weights of $(x,y)$ become the modular weights.
\item[\textup{(c)}] Let $\pi_B$, $\pi_H$ send a point of $M_B$, $M_H$ to the unique point of the $(\bar x,\bar y)$-plane of $M_A$ whose spectral curve, together with the differential $d\lambda/w$, is isomorphic to that of the given point; uniqueness is understood in the plane of the coordinates $(x,y)$, since the spectral data do not depend on $t^1$. Then $\pi_B$ forgets the marked point of order two, and $\pi_H$ forgets the marked point $T$ of order three of the spectral curve. Over the complement of the discriminant they are connected coverings of degrees $3=[SL_2(\Z):\Gamma_0(2)]$ and $8=[SL_2(\Z):\Gamma_1(3)]$, with monodromy groups $SL_2(\mathbb F_2)\simeq S_3$ and $SL_2(\mathbb F_3)$. Since $q(T)=q(-T)$, the marked element of the two-valued group is forgotten by the induced map $M_H/\{\pm1\}\to M_A$, $(x,y)\sim(-x,-y)$, which is a covering of degree $4$ with monodromy group $A_4$. The spectral $R$-matrices of~\cite{BuPhD} are globally gauge equivalent along $\pi_B$, $\pi_H$.
\item[\textup{(d)}] The irreducible components of the discriminant of $M_A$, $M_B$, $M_H$ correspond to the cusps of $X(1)$, $X_0(2)$, $X_0(3)$, and their multiplicities are the widths of the cusps. Along the discriminant the spectral two-valued group becomes the two-valued group defined by the Cayley cubic at nodal points and the additive two-valued group at cuspidal points.
\end{enumerate}
\end{theoremA}

Part~(a) is Theorem~\ref{thm:BH} together with Propositions~\ref{prop:torsion}, \ref{prop:DS} and Corollary~\ref{cor:noA3}. Parts~(b)--(d) are Theorem~\ref{thm:level}, Remark~\ref{rem:modular} and Propositions~\ref{prop:monodromy} and~\ref{prop:degenerations}. The normal forms, the rings of modular forms of levels $2$ and $3$, and the monodromy of torsion points are classical~\cite{Husemoller,DiamondShurman,MahowaldRezk,Silverman}, and we use them as tools. To our knowledge the new point is that they appear as the spectral data of the classical polynomial Frobenius manifolds. Moreover, the two-valued group language describes the marked element intrinsically, through the four coefficients of the universal law, without reference to the spectral curve. The Coxeter groups $B_3$, $H_3$ enter through Dubrovin's potentials; the level structures concern the spectral curve and should not be confused with them.

The paper is organised around Theorem~A as follows. Section~\ref{sec:prelim} recalls the results of~\cite{BuPhD} that we use. Section~\ref{sec:marked} defines elements of order two and three in an arbitrary two-valued group and describes them for the universal law: they are the zeros of a cubic $\Psi_{2,k}(X)$ and of a quartic $\Psi_{3,k}(X)$, linear in $k$, which in the coordinate $\lambda=1/X$ become $4P(\lambda)$ and minus the $3$-division polynomial (Proposition~\ref{prop:DS}). Each such element generates one of the only two involutive two-valued group laws on a two-element set (Proposition~\ref{prop:twoelement}). Section~\ref{sec:translation} shows that the tangent algebra and the spectral two-valued group at any point of a three-dimensional Frobenius manifold are isomorphic to those of the $A_3$ manifold at a suitable point (Proposition~\ref{prop:translation}). Proposition~\ref{prop:ntorsion} extends the description to points of any finite order. Sections~\ref{sec:ABH} and~\ref{sec:level} prove Theorem~A. Section~\ref{sec:level} also determines all points of finite order defined over $\C(x,y)$ (Theorem~\ref{thm:rationaltorsion}): they are the marked points of $B_3$ and $H_3$ and nothing else. This explains why only the levels $1,2,3$ occur, and gives the relation $h=4b/a-2$ between the Coxeter number and the weights $a\le b$ of the modular generators (Remark~\ref{rem:coxeter}). The marked element also produces a new spectral curve by a cyclic isogeny: for $B_3$ and $H_3$ the quotient curve is again a spectral curve of the same potential, at the image of the point under an explicit polynomial automorphism of the flat coordinates, which induces the Atkin--Lehner involution $w_2$, respectively $w_3$ (Theorem~\ref{thm:isogeny}). A double cover of the spectral curve of $H_3$ by a curve of genus two carries, after the choice of a Weierstrass point, a point of order six on its Jacobian; it gives a four-element two-valued subgroup of the Kummer surface that contains both two-element laws of $B_3$ and $H_3$, together with periodic algebraic correspondences (Theorem~\ref{thm:Kummer}, Corollary~\ref{cor:Kummerperiodic}).

Sections~\ref{sec:BB} and~\ref{sec:trig} treat a complementary question: whether the two-valued group can be read off an $R$-matrix itself. The $R$-matrices of~\cite{BuPhD} are rational in the spectral parameters and gauge equivalent on the semisimple locus, so they cannot detect the modulus of the spectral curve. For the $N$-dimensional Baxter--Belavin $R$-matrix~\cite{Baxter1972,Belavin1981} attached to the spectral curve, the normalised trace of the unitarity relation,
\[
\mathcal J(z)=\frac{\tr\bigl(R_{12}(z)R_{21}(-z)\bigr)}{\tr R(z)\,\tr R(-z)},
\]
is a coordinate on $E/\{\pm1\}$ that satisfies the two-valued addition theorem and determines the $j$-invariant (Theorem~\ref{thm:BB}). For the rational solutions it is identically $1$ (Proposition~\ref{prop:Jrational}). At a point $T$ of finite order of the parameter $\hbar$, in particular at the marked point of $H_3$, the $R$-matrix has a simple pole, and its expansion there is, up to constant twists, the quasi-classical expansion with the Belavin--Drinfeld classical $r$-matrix (Proposition~\ref{prop:torsionhbar}). Suitable limits of the scalar invariant at the points of order two and three place the marked element at infinity and realise the two marked laws (Theorem~\ref{thm:Jtorsion}). The isogenies of Theorem~\ref{thm:isogeny} act on the coefficients of the Baxter--Belavin $R$-matrices by a cyclic distribution identity; for $H_3$, where the order of the marked point equals $N=3$, this is a discrete Fourier transform (Theorem~\ref{thm:cyclicisogeny}, Corollary~\ref{cor:FourierH}). In the trigonometric limit it leads to the Cayley cubic $X^2+Y^2+Z^2-XYZ=4$ (Theorem~\ref{thm:Cayley}), which by Theorem~A(d) defines the spectral two-valued group of the Frobenius manifold at the nodal points of its discriminant. The ingredients here are classical, and what is new is the connection made by $\mathcal J$. We stress that the Baxter--Belavin $R$-matrix is built on the spectral curve, not from the Frobenius multiplication: the two parts of the paper share the curve $E_p$, and a direct relation between the elliptic $R$-matrix and the multiplication of $A_p$ is not established here (see Section~\ref{sec:open}). Section~\ref{sec:open} lists open questions.

\section{Preliminaries}\label{sec:prelim}

\subsection{The universal law and its elliptic realisation}
For $k=(k_2,k_4,k_6,k_8)\in\C^4$ and the elementary symmetric functions $\sigma_1,\sigma_2,\sigma_3$ of $X,Y,Z$ put
\begin{equation}\label{eq:B}
B_k(X,Y,Z)=\sigma_1^2-4\sigma_2+k_2\sigma_3+k_4\sigma_1\sigma_3+k_6\sigma_2\sigma_3+k_8\sigma_3^2 .
\end{equation}
The roots in $Z$ of $B_k(X,Y,Z)=0$ are the two values of $X*Y$; the unit is $X=0$ and the inverse is the identity. The law is associative if and only if $k$ lies on the quadric $\cQ=\{4k_8-k_4^2+k_2k_6=0\}$~\cite{BK2026}. For $s=(s_1,s_2,s_3)$ let
\[
P_s(\lambda)=\lambda^3-s_1\lambda^2+s_2\lambda-s_3,\qquad k(s)=(4s_1,\,-2s_2,\,4s_3,\,s_2^2-4s_1s_3).
\]
The map $s\mapsto k(s)$ is a bijection $\C^3\to\cQ$, and $B_{k(s)}$, written in the coordinate $X=1/\lambda$, is the two-valued law $q(P)*q(Q)=[q(P+Q),q(P-Q)]$ of the curve $E_s\colon w^2=P_s(\lambda)$ with neutral element at infinity~\cite{BuPhD}. The point $X=\infty$ corresponds to $\lambda=0$. If $E_s$ is nonsingular, $B_{k(s)}$ is a two-valued group on $\PP^1$. If $E_s$ is singular, $B_{k(s)}$ is a two-valued group on the image in $\PP^1$ of the smooth locus of $E_s$, and the correspondence $B_{k(s)}=0$ has a base point at $X^*=1/r$, where $r$ is the multiple root of $P_s$: there $B_{k(s)}(X^*,X^*,Z)\equiv0$, so the product $X^**X^*$ is not defined. For example, for $P_s=(\lambda-1)^2(\lambda+1)$ one has $k(s)=(4,2,-4,5)$ and $B_{k(s)}(1,1,Z)\equiv0$. Thus associativity of $B_k$ as a polynomial identity does not by itself give an everywhere defined law on the compactification.

\subsection{Three-dimensional Frobenius manifolds}
For Dubrovin's normalised potential~\cite{Dubrovin1996}
\[
F=\tfrac12(t^1)^2t^3+\tfrac12t^1(t^2)^2+f(x,y),\qquad x=t^2,\quad y=t^3,
\]
put $b=f_{xxx}$, $a=f_{xxy}$, $c=f_{xyy}$, $d=f_{yyy}$, $e_\alpha=\partial/\partial t^\alpha$. The multiplication in the tangent space at a point $p$ is
\begin{equation}\label{eq:table}
e_1=1,\qquad e_2^2=ae_1+be_2+e_3,\qquad e_2e_3=ce_1+ae_2,\qquad e_3^2=de_1+ce_2,
\end{equation}
and it is associative if and only if the WDVV equation $a^2-bc=d$ holds. In that case the tangent algebra $A_p$ is isomorphic to $\C[t]/(P_p(t))$, $e_2\mapsto t$, $e_3\mapsto t^2-bt-a$, where
\begin{equation}\label{eq:Pp}
P_p(\lambda)=\det(\lambda-L_{e_2})=\lambda^3-b\lambda^2-2a\lambda-c ,
\end{equation}
and the spectral two-valued group at $p$ is $B_{k(p)}$ with $k(p)=4(b,a,c,a^2-bc)=4(b,a,c,d)$~\cite{BuPhD}.

Throughout the paper, the \emph{discriminant} of the Frobenius manifold means the set $\Sigma=\{p\colon\disc P_p=0\}$, where the spectral curve $E_p$ is singular; its complement is the \emph{nonsingular locus}. The set $\Sigma$ should not be confused with the discriminant of Dubrovin's intersection form.

\subsection{The rational $R$-matrices}
For a unital algebra $\cA$ and constants $\alpha,\beta$, the operator
\begin{equation}\label{eq:Rop}
R_{\alpha,\beta}(U,V)(\xi\otimes\eta)=\alpha(U-V)\,1\otimes\xi\eta+\beta(U-V)\,\xi\eta\otimes1-(\alpha U-\beta V)\,\eta\otimes\xi
\end{equation}
satisfies the QYBE if $\cA$ is associative~\cite{NP2006}; conversely, for $\alpha+\beta\ne0$ the QYBE forces associativity~\cite{BuPhD}. It satisfies $R_{\alpha,\beta}(U,V)\,\tau R_{\alpha,\beta}(V,U)\tau=(\alpha U-\beta V)(\alpha V-\beta U)\,\id$, where $\tau$ is the flip. Since $R_{\alpha,\beta}$ is built from the multiplication, the unit and the flip, an isomorphism $g\colon\cA\to\mathcal B$ of unital algebras gives $R^{\mathcal B}=(g\otimes g)R^{\cA}(g\otimes g)^{-1}$~\cite{BuPhD}.

\section{Elements of order two and three}\label{sec:marked}

\begin{definition}
Let $G$ be a two-valued group with unit $e$ and identity inverse. We say that an element $u\in G$ has \emph{order two} if $u*u=[e,e]$, and \emph{order three} if $u*u=[e,u]$. We denote by $G[2]$ and $G[3]$ the sets of elements of order two and three together with $e$. A two-valued group with a distinguished element $u\ne e$ of order two or three will be called \emph{marked}.

The names are justified by the following proposition.
\end{definition}

\begin{proposition}\label{prop:torsion}
Let $E$ be a nonsingular elliptic curve, $G=E/\{\pm1\}$ and $q\colon E\to G$ the quotient map. Then
\[
G[2]=q(E[2]),\qquad G[3]=q(E[3]).
\]
Hence $|G[2]|=4$ and $|G[3]|=5$. Moreover, $u\in G[2]$ if and only if $u*v$ is a double point $[w,w]$ for every $v\in G$.
\end{proposition}

\begin{proof}
For $u=q(T)$ we have $u*u=[q(2T),q(0)]=[q(2T),e]$. Hence $u*u=[e,e]$ if and only if $2T=O$, and $u*u=[e,u]$ if and only if $2T=\pm T$, i.e.\ $T=O$ or $3T=O$. The cardinalities follow from $E[n]\simeq(\Z/n\Z)^2$: $E[2]$ has four points, each fixed by $T\mapsto-T$; $E[3]$ has nine points, and the eight nonzero ones form four pairs $\pm T$. If $2T=O$, then $P+T=P-T$ for every $P$, so $q(P)*u=[q(P+T),q(P+T)]$. Conversely, if $u*v$ is always a double point, take $v=u$.
\end{proof}

In the coordinate $X$ the two-valued square $X*X$ is explicit. Since $B_k(X,X,0)=0$ by the inverse axiom, one root of $B_k(X,X,Z)$ is $Z=0$; a direct expansion gives
\begin{equation}\label{eq:square}
B_k(X,X,Z)=Z\bigl(D_k(X)\,Z-X\,\Psi_{2,k}(X)\bigr),
\end{equation}
where
\[
D_k(X)=1+k_4X^2+2k_6X^3+k_8X^4,\qquad \Psi_{2,k}(X)=4-k_2X-2k_4X^2-k_6X^3.
\]
Thus, if $D_k(X)$ and $X\Psi_{2,k}(X)$ do not vanish simultaneously, $X*X=[0,\delta_k(X)]$ with $\delta_k(X)=X\Psi_{2,k}(X)/D_k(X)\in\PP^1$. If they vanish simultaneously, $B_k(X,X,Z)\equiv0$ and $X$ is a base point of the correspondence (Section~\ref{sec:prelim}).

\begin{proposition}\label{prop:DS}
Put
\[
\Psi_{3,k}(X)=D_k(X)-\Psi_{2,k}(X)=k_8X^4+3k_6X^3+3k_4X^2+k_2X-3 .
\]
\begin{enumerate}
\item[\textup{(i)}] Let $X\ne0$ be finite and not a common zero of $\Psi_{2,k}$ and $D_k$; for $k=k(s)$ this holds for every $X$ if the curve $E_s$ is nonsingular. Then $X$ has order two if and only if $\Psi_{2,k}(X)=0$, and order three if and only if $\Psi_{3,k}(X)=0$.
\item[\textup{(ii)}] For $k=k(s)\in\cQ$ and $\lambda=1/X$,
\[
\lambda^3\,\Psi_{2,k(s)}(1/\lambda)=4P_s(\lambda),\qquad \lambda^4\,\Psi_{3,k(s)}(1/\lambda)=-\psi_3(\lambda),
\]
where $\psi_3(\lambda)=3\lambda^4-4s_1\lambda^3+6s_2\lambda^2-12s_3\lambda+4s_1s_3-s_2^2$ is the $3$-division polynomial of $w^2=P_s(\lambda)$.
\end{enumerate}
\end{proposition}

\begin{proof}
(i) By~\eqref{eq:square}, $u=X$ has order two if and only if $\delta_k(X)=0$, and order three if and only if $\delta_k(X)=X$. Since $X\ne0$ and $(D_k(X),\Psi_{2,k}(X))\ne(0,0)$, the first condition is $\Psi_{2,k}(X)=0$, and then $D_k(X)\ne0$. If $D_k(X)=0$, then $\delta_k(X)=\infty\ne X$ and $\Psi_{3,k}(X)=-\Psi_{2,k}(X)\ne0$; if $D_k(X)\ne0$, the condition $\delta_k(X)=X$ is $\Psi_{2,k}(X)=D_k(X)$, i.e.\ $\Psi_{3,k}(X)=0$. For nonsingular $E_s$ the two-valued product $X*X$ is defined for every $X$, so by~\eqref{eq:square} there is no common zero of $D_{k(s)}$ and $X\Psi_{2,k(s)}$.
(ii) The first identity is a direct substitution of $k(s)$. For the second, write the curve as $w^2=\lambda^3+a_2\lambda^2+a_4\lambda+a_6$ with $a_2=-s_1$, $a_4=s_2$, $a_6=-s_3$. Then the $3$-division polynomial is $\psi_3=3\lambda^4+4a_2\lambda^3+6a_4\lambda^2+12a_6\lambda+4a_2a_6-a_4^2$~\cite[Ex.~III.3.7]{Silverman}, and substitution gives the identity.
\end{proof}

Thus, on the nonsingular locus, the three elements $X\ne0$ of order two are $X=1/\lambda_i$, where $\lambda_i$ are the roots of $P_s$ (one of them at infinity if $s_3=0$). The four elements $X\ne0$ of order three are $X=1/\mu_j$, where $\mu_j$ are the roots of $\psi_3$. Both descriptions are polynomial in $k$. On the discriminant, however, the polynomials $\Psi_{2,k}$ and $\Psi_{3,k}$ also vanish at the base point: for $P_s=(\lambda-1)^2(\lambda+1)$ one has $\Psi_{2,k(s)}(1)=\Psi_{3,k(s)}(1)=D_{k(s)}(1)=0$, and $X=1$ is not an element of order three. There the criterion of (i) applies only on the image of the smooth locus.

\begin{proposition}\label{prop:twoelement}
On a two-element set $\{e,u\}$ with unit $e$ and identity inverse there are exactly two two-valued group laws:
\[
u*u=[e,e]\qquad\text{and}\qquad u*u=[e,u].
\]
The first is the two-valued group $x*y=[xy,xy]$ of the group $\Z/2\Z$, and the second is the coset two-valued group $(\Z/3\Z)/\{\pm1\}$. Consequently, every element $u\ne e$ of $G[2]$, respectively of $G[3]$, generates a two-element two-valued subgroup $\{e,u\}\subset G$ isomorphic to the first, respectively the second, of these two-valued groups.
\end{proposition}

\begin{proof}
The unit axiom fixes $e*e$, $e*u$, $u*e$, and the inverse axiom requires $e\in u*u$; so $u*u$ is $[e,e]$ or $[e,u]$. The first is the law $x*y=[xy,xy]$ of $\Z/2\Z$. For the second, the coset two-valued group of $\Z/3\Z$ with respect to $\{\pm1\}$ has two classes $\{0\}$ and $\{\pm1\}$, and $\{\pm1\}*\{\pm1\}=[\{0\},\{\pm1\}]$. Both are associative, being coset two-valued groups of groups. The last statement follows from Proposition~\ref{prop:torsion}.
\end{proof}

The same mechanism works for points of any finite order. Write
\[
B_k(X,Y,Z)=F_0(X,Y)\,Z^2+F_1(X,Y)\,Z+(X-Y)^2,
\]
where
\[
F_0=1+k_4XY+k_6XY(X+Y)+k_8X^2Y^2,\qquad F_1=-2(X+Y)+k_2XY+k_4XY(X+Y)+k_6X^2Y^2 .
\]

\begin{proposition}\label{prop:ntorsion}
Let $E=E_s$ be nonsingular, $k=k(s)$, $G=E/\{\pm1\}$, and for $u=q(T)$ put $u^{[m]}=q(mT)$, $m\ge0$.
\begin{enumerate}
\item[\textup{(i)}] $u*u^{[m]}=[u^{[m+1]},u^{[m-1]}]$ for $m\ge1$. Hence, if $X_m$ denotes the coordinate of $u^{[m]}$ and $F_0(X,X_m)\ne0$,
\[
X_{m+1}+X_{m-1}=-\frac{F_1(X,X_m)}{F_0(X,X_m)},\qquad X_{m+1}X_{m-1}=\frac{(X-X_m)^2}{F_0(X,X_m)},
\]
with $X_0=0$, $X_1=X$. In particular $X_2=\delta_k(X)$, and every $X_m$ is a rational function of $X$ whose coefficients are polynomials in $k$.
\item[\textup{(ii)}] For $n\ge2$ the set $G[n]=q(E[n])=\{u\colon u^{[n]}=e\}$ is a two-valued subgroup of $G$ with $(n^2+1)/2$ elements for odd $n$ and $(n^2+4)/2$ elements for even $n$. Its elements $X\ne0$ are the zeros of
\[
\Phi_{n,k}(X)=X^{n^2-1}\,\psi_n^2(1/X),
\]
where $\psi_n^2$ is the square of the $n$-division polynomial of $w^2=P_s(\lambda)$, a polynomial in $\lambda$ of degree $n^2-1$; the coefficients of $\Phi_{n,k}$ are polynomials in $k$. The unit $X=0$ is never a zero, since $\Phi_{n,k}(0)=n^2$; an element with $X=\infty$ (that is, $\lambda=0$) belongs to $G[n]$ exactly when $\deg\Phi_{n,k}<n^2-1$. For odd $n$ every element $u\ne e$ of $G[n]$ is a double zero of $\Phi_{n,k}$. For even $n$ the polynomial $\psi_n^2$ contains the factor $4P_s$, so the three elements of order two (the zeros of $\Psi_{2,k}$) are always among the zeros, as simple zeros. By Proposition~\ref{prop:DS}, $\Phi_{2,k}=\Psi_{2,k}$ and $\Phi_{3,k}=\Psi_{3,k}^2$.
\item[\textup{(iii)}] If $T$ has exact order $n$, then $\{u^{[m]}\colon 0\le m\le\lfloor n/2\rfloor\}$ is a two-valued subgroup of $G$ isomorphic to the coset two-valued group $(\Z/n\Z)/\{\pm1\}$. For $n=2,3$ these are the two-element two-valued groups of Proposition~\ref{prop:twoelement}.
\end{enumerate}
\end{proposition}

\begin{proof}
(i) By definition of the coset two-valued group, $q(T)*q(mT)=[q(T+mT),q(T-mT)]=[q((m+1)T),q((m-1)T)]$. The two values are the roots in $Z$ of $B_k(X,X_m,Z)=0$, and Vieta's formulas give the recursion. The coefficients of $F_0$, $F_1$ are linear in $k$, which gives the last statement by induction; $X_2=-F_1(X,X)/F_0(X,X)=\delta_k(X)$ by~\eqref{eq:square}. (ii) $u^{[n]}=e$ if and only if $nT=O$. Since $E[n]\simeq(\Z/n\Z)^2$ is a subgroup stable under $T\mapsto-T$, its image is closed under the two-valued product; the points of $E[n]$ fixed by $-1$ are those of $E[2]\cap E[n]$, which gives the count. The $\lambda$-coordinates of the points of $E[n]\setminus\{O\}$ are the roots of $\psi_n^2$~\cite[Ex.~III.3.7]{Silverman}. The coefficients of $\psi_n^2$ are polynomials in $s$, and $s=(k_2/4,-k_4/2,k_6/4)$ is a polynomial function of $k$. (iii) The cyclic subgroup $\langle T\rangle\simeq\Z/n\Z$ is stable under $-1$, and $q(\langle T\rangle)$ consists of the classes $q(mT)$, $0\le m\le\lfloor n/2\rfloor$.
\end{proof}

\section{Reduction to the potential \texorpdfstring{$A_3$}{A3}}\label{sec:translation}

The translation $\lambda=\mu+b/3$ removes the quadratic term of the spectral cubic~\eqref{eq:Pp}:
\begin{equation}\label{eq:depressed}
P_p(\mu+b/3)=\mu^3-2\bar y\,\mu-\bar x,\qquad \bar y=a+\frac{b^2}{6},\qquad \bar x=c+\frac{2ab}{3}+\frac{2b^3}{27}.
\end{equation}
The right-hand side is the spectral cubic of Dubrovin's $A_3$ potential $f_A(x,y)=\tfrac14x^2y^2+\tfrac1{60}y^5$ at the point $(\bar x,\bar y)$, for which $(b,a,c,d)=(0,y,x,y^2)$~\cite{Dubrovin1996,BuPhD}.

\begin{proposition}\label{prop:translation}
Let $p$ be a point of a three-dimensional Frobenius manifold with structure constants $(a,b,c,d)$, and let $\pi(p)=(\bar x,\bar y)$ be given by~\eqref{eq:depressed}.
\begin{enumerate}
\item[\textup{(i)}] The linear map $\mathsf J\colon A_p\to A^{A_3}_{\pi(p)}$,
\[
\mathsf J(e_1)=e^A_1,\qquad \mathsf J(e_2)=e^A_2+\frac b3\,e^A_1,\qquad \mathsf J(e_3)=e^A_3-\frac b3\,e^A_2-\frac{b^2}{18}\,e^A_1,
\]
is an isomorphism of unital algebras with $\det\mathsf J=1$, for every $p$, including the points where $P_p$ has multiple roots.
\item[\textup{(ii)}] The coordinate change $X_A=X/(1-bX/3)$, which fixes the unit $X=0$, identifies the spectral two-valued group $B_{k(p)}$ with $B_{k(\pi(p))}$.
\item[\textup{(iii)}] For all $\alpha,\beta,U,V$,
\[
R^{A_3}_{\pi(p);\alpha,\beta}(U,V)=(\mathsf J\otimes\mathsf J)\,R_{p;\alpha,\beta}(U,V)\,(\mathsf J\otimes\mathsf J)^{-1}.
\]
\end{enumerate}
\end{proposition}

\begin{proof}
(i) In $A_p\simeq\C[t]/(P_p)$ we have $e_3=t^2-bt-a$, and in the $A_3$ algebra $\C[\mu]/(\mu^3-2\bar y\mu-\bar x)$ we have $e^A_2=\mu$, $e^A_3=\mu^2-\bar y$. The substitution $t\mapsto\mu+b/3$ is an isomorphism of these quotient rings by~\eqref{eq:depressed}. It sends $e_3$ to $\mu^2-\tfrac b3\mu-\tfrac{2b^2}9-a=e^A_3-\tfrac b3e^A_2-\tfrac{b^2}{18}$, using $\bar y=a+b^2/6$. The matrix of $\mathsf J$ is unipotent upper triangular.
(ii) The translation $\lambda=\mu+b/3$ is an isomorphism of the curves $w^2=P_p(\lambda)$ and $w^2=\mu^3-2\bar y\mu-\bar x$ that preserves the point at infinity, hence the group law. In the coordinates $X=1/\lambda$ and $X_A=1/\mu$ it reads $X_A=X/(1-bX/3)$. The identity of polynomial laws extends from the nonsingular locus to all $p$ by continuity.
(iii) This is the naturality of~\eqref{eq:Rop} under algebra isomorphisms.
\end{proof}

Thus, up to a global polynomial gauge transformation, the spectral data at every point $p$ of a three-dimensional Frobenius manifold are those of the $A_3$ manifold at the point $\pi(p)$. This is an algebraic correspondence between tangent algebras; it is not an isomorphism of Frobenius manifolds, since $\pi$ does not preserve the metric or the flat structure. What distinguishes particular potentials is how the spectral two-valued group varies with $p$, and in particular whether some of its distinguished elements depend polynomially on the flat coordinates.

\section{The potentials \texorpdfstring{$A_3$}{A3}, \texorpdfstring{$B_3$}{B3} and \texorpdfstring{$H_3$}{H3}}\label{sec:ABH}

Dubrovin's polynomial potentials of types $A_3$, $B_3$, $H_3$ in the normalisation of Section~\ref{sec:prelim} are~\cite{Dubrovin1996}
\[
f_A=\tfrac14x^2y^2+\tfrac1{60}y^5,\qquad
f_B=\tfrac16x^3y+\tfrac16x^2y^3+\tfrac1{210}y^7,\qquad
f_H=\tfrac16x^3y^2+\tfrac1{20}x^2y^5+\tfrac1{3960}y^{11}.
\]
They are quasi-homogeneous: $f_A(s^3x,s^2y)=s^{10}f_A$, $f_B(s^2x,sy)=s^7f_B$, $f_H(s^3x,sy)=s^{11}f_H$. Their structure constants are
\[
\begin{array}{c|cccc}
 & b & a & c & d\\\hline
A_3 & 0 & y & x & y^2\\
B_3 & y & x+y^2 & 2xy & x^2+y^4\\
H_3 & y^2 & 2xy+\tfrac12y^4 & x^2+2xy^3 & 3x^2y^2+\tfrac14y^8
\end{array}
\]
and in each case $a^2-bc=d$.

\subsection{The marked points}
For $B_3$ the spectral cubic factors:
\[
P_B(\lambda)=(\lambda+y)(\lambda^2-2y\lambda-2x).
\]
Hence $T_B=(-y,0)$ is a point of order two on $E_B\colon w^2=P_B(\lambda)$, and $\tau_B=q(T_B)$ is an element of order two of the spectral two-valued group; its spectral coordinate $\lambda=-y$ is a polynomial in the flat coordinates. In the coordinate $X=1/\lambda$ it is $\tau_B=-1/y$, a root of $\Psi_{2,k_B}$; thus $\tau_B=[-1:y]$ is a regular section of the family of projective lines $\PP^1$ on which the spectral two-valued groups are defined.

For $H_3$,
\[
P_H(\lambda)=\lambda^3-y^2\lambda^2-(4xy+y^4)\lambda-x^2-2xy^3,
\]
and in the coordinate $z=\lambda+y^2$ the spectral curve becomes
\[
w^2=z^3-(2yz+x-y^3)^2 .
\]
The line $w=i(2yz+x-y^3)$ meets the curve only at $z=0$, with multiplicity three. Hence $T_H=(\lambda,w)=(-y^2,\,i(x-y^3))$ is a flex, i.e.\ a point of order three, and $\tau_H=q(T_H)$ is an element of order three. Its spectral coordinate $\lambda=-y^2$ is a polynomial; in the coordinate $X$ it is $\tau_H=-1/y^2=[-1:y^2]$, a root of $\Psi_{3,k_H}$ and not of $\Psi_{2,k_H}$. The structure constants of $H_3$ are invariant under $(x,y)\mapsto(-x,-y)$, while $T_H\mapsto-T_H$; hence $\tau_H=q(T_H)$ is invariant, while the point $T_H$ of the curve is not.

The discriminants are
\[
\disc P_A=32y^3-27x^2,\qquad \disc P_B=4(2x-3y^2)^2(2x+y^2),\qquad \disc P_H=-(x-y^3)^3(27x+5y^3).
\]

\subsection{Comparison with \texorpdfstring{$A_3$}{A3}}

\begin{theorem}\label{thm:BH}
Let $\pi_B,\pi_H$ be the maps~\eqref{eq:depressed} for $B_3$ and $H_3$:
\[
\pi_B(x,y)=\Bigl(\tfrac83xy+\tfrac{20}{27}y^3,\ x+\tfrac76y^2\Bigr),\qquad
\pi_H(x,y)=\Bigl(x^2+\tfrac{10}3xy^3+\tfrac{11}{27}y^6,\ 2xy+\tfrac23y^4\Bigr).
\]
\begin{enumerate}
\item[\textup{(i)}] $\pi_B$ and $\pi_H$ are quasi-homogeneous: with weights $(2,1)$ for $B_3$, $(3,1)$ for $H_3$ and $(3,2)$ for $A_3$ they have weighted degrees $(3,2)$ and $(6,4)$. Moreover $\pi_B^*(\disc P_A)=\disc P_B$ and $\pi_H^*(\disc P_A)=\disc P_H$.
\item[\textup{(ii)}] Over the nonsingular locus of $A_3$, $\pi_B$ is the three-sheeted covering whose sheets correspond to the choices of an element $u\ne e$ of order two of the spectral two-valued group of $A_3$. The inverse is
\[
y=-\tfrac34r,\qquad x=\bar y-\tfrac{21}{32}r^2,
\]
where $r$ is a root of $r^3-2\bar yr-\bar x=0$; under $\pi_B$ the marked point $T_B$ corresponds to the root $r=-4y/3$.
\item[\textup{(iii)}] Over the nonsingular locus of $A_3$, $\pi_H$ is the eight-sheeted covering whose sheets correspond to the choices of a nonzero point $(r,w_0)$ of order three on $w^2=\mu^3-2\bar y\mu-\bar x$. The inverse is
\[
y=\frac{m}{2i},\qquad x=y^3+\frac{w_0}{i},\qquad m=\frac{3r^2-2\bar y}{2w_0},
\]
and under $\pi_H$ the marked point $T_H$ corresponds to $(r,w_0)=(-\tfrac43y^2,\,i(x-y^3))$. The map $\pi_H$ factors through $(x,y)\mapsto(-x,-y)$, and the quotient is the four-sheeted covering whose sheets correspond to the elements $u\ne e$ of order three.
\item[\textup{(iv)}] The spectral $R$-matrices of $B_3$ and $H_3$ are globally gauge equivalent to those of $A_3$:
\[
R^{A_3}_{\pi(x,y);\alpha,\beta}(U,V)=(\mathsf J\otimes\mathsf J)\,R^{B_3,H_3}_{(x,y);\alpha,\beta}(U,V)\,(\mathsf J\otimes\mathsf J)^{-1},
\]
with $\mathsf J$ as in Proposition~\ref{prop:translation} and $b=y$, respectively $b=y^2$.
\end{enumerate}
\end{theorem}

\begin{proof}
(i) The formulas follow from~\eqref{eq:depressed} and the table. Quasi-homogeneity and the discriminant identities are direct substitutions; since a translation does not change the discriminant, the latter also follow from~\eqref{eq:depressed}.

(ii) In the $\mu$-coordinate the marked root $\lambda=-y$ of $P_B$ becomes $r=-y-y/3=-\tfrac43y$. Conversely, let $r$ be a root of $\mu^3-2\bar y\mu-\bar x$. Put $y=-3r/4$ and $x=\bar y-\tfrac76y^2=\bar y-\tfrac{21}{32}r^2$. Then the second component of $\pi_B(x,y)$ is $\bar y$, and $r=-4y/3$ is a root of the $A_3$ cubic at $\pi_B(x,y)$. That cubic has the same coefficient $\bar y$ and shares the root $r$, so its constant term is $r^3-2\bar yr=\bar x$. Hence $\pi_B(x,y)=(\bar x,\bar y)$, and the preimages of a point with three distinct roots are in bijection with the roots. By Proposition~\ref{prop:DS} these are the elements $u\ne e$ of order two. The number of sheets agrees with the weighted B\'ezout number $(3\cdot2)/(2\cdot1)=3$.

(iii) In the $\mu$-coordinate, $T_H$ becomes $(r,w_0)=(-y^2-y^2/3,\ i(x-y^3))=(-\tfrac43y^2,\,i(x-y^3))$. Conversely, let $(r,w_0)$ be a point of order three on the nonsingular curve $w^2=\mu^3-2\bar y\mu-\bar x$. Then $w_0\ne0$, since points with $w=0$ have order two. The tangent at $(r,w_0)$ has slope $m=(3r^2-2\bar y)/(2w_0)$ and meets the curve only at $(r,w_0)$, so
\[
\mu^3-2\bar y\mu-\bar x=(\mu-r)^3+\bigl(m(\mu-r)+w_0\bigr)^2 .
\]
Comparing the coefficients of $\mu^2$ gives $m^2=3r$. Comparing with the $H_3$ curve in the coordinate $z=\mu-r$, $w^2=z^3-(2yz+x-y^3)^2$, gives $2iy=m$ and $i(x-y^3)=w_0$, i.e.\ the stated inverse. Hence the preimages are in bijection with the eight nonzero points of order three. The number agrees with the weighted B\'ezout number $(6\cdot4)/(3\cdot1)=8$. Replacing $(r,w_0)$ by $(r,-w_0)$ changes $(m,w_0)$ to $(-m,-w_0)$, hence $(x,y)$ to $(-x,-y)$, which gives the last statement.

(iv) This is Proposition~\ref{prop:translation}(iii).
\end{proof}

\begin{remark}\label{rem:ABH}
For $A_3$ there is no such element, even a rational one (Corollary~\ref{cor:noA3}). Thus the spectral two-valued group of $B_3$ contains the two-element subgroup $\{e,\tau_B\}$, isomorphic to the two-valued group $x*y=[xy,xy]$ of $\Z/2\Z$, and that of $H_3$ contains the two-element subgroup $\{e,\tau_H\}$, isomorphic to $(\Z/3\Z)/\{\pm1\}$; for $A_3$ no such subgroup depends rationally on the flat coordinates. The polynomial dependence of the spectral coordinates of $T_B$ and $T_H$ on $(x,y)$ reflects the quasi-homogeneity of the potentials. On the discriminant the identities above remain valid as polynomial identities~\cite{BuPhD}; the degeneration of the two-valued groups there is described in Proposition~\ref{prop:degenerations}.
\end{remark}

\section{Level structures, monodromy and degenerations}\label{sec:level}

\subsection{The three potentials and level structures}
The marked points of Section~\ref{sec:ABH} have a classical meaning: the spectral curves of $A_3$, $B_3$ and $H_3$ are, in suitable coordinates, the normal forms of elliptic curves without a marked point, with a marked point of order two, and with a marked point of order three.

\begin{theorem}\label{thm:level}
\begin{enumerate}
\item[\textup{(i)}] \textup{(}$A_3$\textup{)} With $\xi=\lambda$, $\eta=2w$, the spectral curve of $A_3$ is $\eta^2=4\xi^3-g_2\xi-g_3$ with $(g_2,g_3)=(8y,4x)$.
\item[\textup{(ii)}] \textup{(}$B_3$\textup{)} With $\xi=\lambda+y$, the spectral curve of $B_3$ is
\[
w^2=\xi\,(\xi^2+a_2\xi+a_4),\qquad a_2=-4y,\quad a_4=3y^2-2x,
\]
and $T_B$ is the point $(0,0)$.
\item[\textup{(iii)}] \textup{(}$H_3$\textup{)} With $z=\lambda+y^2$ and $W=w-i(2yz+x-y^3)$, the spectral curve of $H_3$ is the Tate normal form
\[
W^2+a_1zW+a_3W=z^3,\qquad a_1=4iy,\quad a_3=2i(x-y^3),
\]
and $T_H$ is the point $(z,W)=(0,0)$.
\item[\textup{(iv)}] The changes of coordinates $(x,y)\mapsto(g_3,g_2)$, $(x,y)\mapsto(a_4,a_2)$, $(x,y)\mapsto(a_3,a_1)$ are triangular polynomial automorphisms of $\C^2$. They are quasi-homogeneous: the weights $(3,2)$, $(2,1)$, $(3,1)$ of $(x,y)$, multiplied by $2$, $2$, $1$ respectively, become the modular weights $(6,4)$, $(4,2)$, $(3,1)$ of $(g_3,g_2)$, $(a_4,a_2)$, $(a_3,a_1)$.
\item[\textup{(v)}] For every point $p$ of a three-dimensional Frobenius manifold, the point $\pi(p)=(\bar x,\bar y)$ of~\eqref{eq:depressed} is given by the classical invariants of the spectral curve:
\[
\bar x=\frac{c_6}{864},\qquad \bar y=\frac{c_4}{96}.
\]
In particular, $\pi_B$ and $\pi_H$ are the maps that forget the marked point. Their numbers of sheets $3$ and $8$ are the indices $[SL_2(\Z):\Gamma_0(2)]=3$ and $[SL_2(\Z):\Gamma_1(3)]=8$, and the four-sheeted quotient of $\pi_H$ corresponds to $[SL_2(\Z):\pm\Gamma_1(3)]=4$.
\item[\textup{(vi)}] The discriminants of the spectral cubics are, up to the factor $16$, the discriminants of the three normal forms:
\[
16\disc P_A=g_2^3-27g_3^2,\qquad 16\disc P_B=16\,a_4^2\,(a_2^2-4a_4),\qquad 16\disc P_H=a_3^3\,(a_1^3-27a_3).
\]
In particular, $a_4=-(2x-3y^2)$, $a_2^2-4a_4=4(2x+y^2)$, $a_3=2i(x-y^3)$ and $a_1^3-27a_3=-2i(27x+5y^3)$, so the irreducible components of the discriminant of the $B_3$ and $H_3$ Frobenius manifolds are the loci where the normal form degenerates.
\end{enumerate}
\end{theorem}

\begin{proof}
(i) This is the change $\xi=\lambda-b/3$, $\eta=2w$ of Section~\ref{sec:BB} with $b=0$, $a=y$, $c=x$. (ii) By Section~\ref{sec:ABH}, $P_B(\xi-y)=\xi\bigl((\xi-y)^2-2y(\xi-y)-2x\bigr)=\xi(\xi^2-4y\xi+3y^2-2x)$. (iii) Put $L=2yz+x-y^3$, so that the curve is $w^2=z^3-L^2$. Substituting $w=W+iL$ gives $W^2+2iLW=z^3$, which is the stated form. At $T_H$ we have $z=0$ and $w=iL$, hence $W=0$. (iv) The inverse changes are $y=g_2/8$, $x=g_3/4$; $y=-a_2/4$, $x=(3a_2^2/16-a_4)/2$; $y=a_1/(4i)$, $x=a_3/(2i)+y^3$. (v) The cubic $\mu^3-2\bar y\mu-\bar x$ is in short Weierstrass form $w^2=\mu^3+A\mu+B$ with $A=-2\bar y$, $B=-\bar x$, for which $c_4=-48A$ and $c_6=-864B$. These quantities do not change under the translation $\lambda=\mu+b/3$. The counts of sheets are those of Theorem~\ref{thm:BH}, and the indices are classical: $SL_2(\Z)$ acts transitively on the three points of order two, with stabiliser $\Gamma_0(2)$, and on the eight points of exact order three, with stabiliser $\Gamma_1(3)$. (vi) For a Weierstrass equation with $a_2=a_4=a_6=0$ one has $b_2=a_1^2$, $b_4=a_1a_3$, $b_6=a_3^2$, $b_8=0$, hence $\Delta=-8b_4^3-27b_6^2+9b_2b_4b_6=a_3^3(a_1^3-27a_3)$~\cite[\S III.1]{Silverman}; for $w^2=\xi(\xi^2+a_2\xi+a_4)$ one has $\Delta=16a_4^2(a_2^2-4a_4)$, and for $\eta^2=4\xi^3-g_2\xi-g_3$ one has $\Delta=g_2^3-27g_3^2$. Substituting the values of $(g_2,g_3)$, $(a_2,a_4)$, $(a_1,a_3)$ and comparing with the discriminants of Section~\ref{sec:ABH} gives the identities.
\end{proof}

\begin{remark}\label{rem:modular}
Over $\C$, the normal forms in (ii) and (iii) are the classical universal families of elliptic curves with a marked point of order two and of order three; see, e.g.,~\cite{Husemoller,DiamondShurman}, and~\cite{MahowaldRezk} for the form (iii) with $\Delta=a_3^3(a_1^3-27a_3)$ inverted. The flat coordinates are, in the first place, coordinates on affine planes. The $(\bar x,\bar y)$-plane of $A_3$ is the space of Weierstrass equations $w^2=\mu^3-2\bar y\mu-\bar x$, that is, of cubic curves $E$, nonsingular away from the discriminant, together with the invariant differential $\omega=d\mu/w$; the normalisation is fixed by the translation $\lambda=\mu+b/3$ in~\eqref{eq:depressed}, which preserves $d\lambda/w$. A rescaling $\mu\mapsto c^{2}\mu$, $w\mapsto c^{3}w$ gives an isomorphic curve with the point $(c^6\bar x,c^4\bar y)$ and the differential $c^{-1}\omega$, so a point of $M_A$ is not determined by the isomorphism class of $E$ or of $E/\{\pm1\}$ alone. A modular form of weight $k$ is a function $F(E,\omega)$ with $F(E,c\,\omega)=c^{-k}F(E,\omega)$; evaluating at $(\C/(\Z+\tau\Z),dz)$ gives a function on the upper half-plane. In this sense the coefficients of the three normal forms are modular forms for $SL_2(\Z)$, $\Gamma_0(2)$ and $\Gamma_1(3)$ of weights $(4,6)$, $(2,4)$ and $(1,3)$, the latter two for curves with a marked point. In each of the three cases they generate the graded ring of modular forms freely. Accordingly, $\dim M_k$ equals the number of monomials of weight $k$: $1+\lfloor k/3\rfloor$ for $\Gamma_1(3)$, and $1+\lfloor k/4\rfloor$ for $\Gamma_0(2)$ and even $k$. Thus, by Theorem~\ref{thm:level}, the flat coordinates of the polynomial Frobenius manifolds of types $A_3$, $B_3$, $H_3$ are, up to triangular polynomial changes, generators of the rings of modular forms of levels $1$, $\Gamma_0(2)$, $\Gamma_1(3)$. Their quasi-homogeneity is the modular weight, and the maps $\pi_B$, $\pi_H$ are the forgetful maps between the corresponding spaces of curves with a fixed invariant differential. The degree $8$ of $\pi_H$ refers to these spaces. On the coarse modular curves the forgetful map $X_1(3)\to X(1)$ has degree $4$, because $-1\in SL_2(\Z)$ identifies $(E,\omega,T)$ with $(E,-\omega,-T)$; on the $(x,y)$-plane of $H_3$ the change $\omega\mapsto-\omega$ is the involution $(x,y)\mapsto(-x,-y)$ of weight $-1$, which sends $T_H$ to $-T_H$.

Theorem~\ref{thm:level}(vi) has the following modular meaning. The irreducible components of the discriminant of the Frobenius manifold correspond to the cusps: one for $A_3$ and two each for $B_3$ and $H_3$, as for $X(1)$, $X_0(2)$ and $X_1(3)/\{\pm1\}=X_0(3)$. The multiplicities of the factors, $1$; $2,1$; $3,1$, are the widths of these cusps. Indeed, by the valence formula each of the factors $a_4$, $a_2^2-4a_4$ (weight $4$) and $a_3$, $a_1^3-27a_3$ (weight $3$) has exactly one zero, which is simple and lies at a cusp, while $\Delta$ has a simple zero in $q=e^{2\pi i\tau}$ and the local parameter at a cusp of width $h$ is $q^{1/h}$. Their sums $1$, $3$, $4$ are the indices of $SL_2(\Z)$, $\Gamma_0(2)$, $\pm\Gamma_1(3)$ in $SL_2(\Z)$, in agreement with the valence formula for the weight-$12$ form $\Delta$.
\end{remark}

\begin{proposition}\label{prop:monodromy}
Let $U=\{(\bar x,\bar y)\colon 27\bar x^2\ne32\bar y^3\}$ be the complement of the discriminant in the $(\bar x,\bar y)$-plane of the $A_3$ manifold.
\begin{enumerate}
\item[\textup{(i)}] The monodromy of the spectral curves $E_{(\bar x,\bar y)}\colon w^2=\mu^3-2\bar y\mu-\bar x$ on $H_1(E,\Z)\simeq\Z^2$ along loops in $U$ is all of $SL_2(\Z)$.
\item[\textup{(ii)}] The restrictions $\pi_B\colon\pi_B^{-1}(U)\to U$ and $\pi_H\colon\pi_H^{-1}(U)\to U$ are connected unramified coverings of degrees $3$ and $8$. Their monodromy groups are $SL_2(\mathbb F_2)\simeq S_3$, acting on $\mathbb F_2^2\setminus\{0\}$, and $SL_2(\mathbb F_3)$, of order $24$, acting on $\mathbb F_3^2\setminus\{0\}$.
\item[\textup{(iii)}] The four-sheeted quotient of $\pi_H$ by $(x,y)\mapsto(-x,-y)$ has monodromy group $PSL_2(\mathbb F_3)\simeq A_4$, acting on the four lines of $\mathbb F_3^2$.
\end{enumerate}
\end{proposition}

\begin{proof}
(i) Monodromy preserves the intersection form, hence lies in $SL_2(\Z)$. Fix $\bar y>0$ and consider the line $\ell=\{\bar y=\mathrm{const}\}$, which meets the discriminant at $\bar x=\pm x_0$, $x_0=\bigl(32\bar y^3/27\bigr)^{1/2}$. At $\bar x=0$ the roots of the cubic are $-\sqrt{2\bar y}<0<\sqrt{2\bar y}$. Moving $\bar x$ along the real segment to $+x_0$, respectively $-x_0$, the roots $-\sqrt{2\bar y}$ and $0$, respectively $0$ and $\sqrt{2\bar y}$, collide. The corresponding vanishing cycles $\delta_1,\delta_2\in H_1(E,\Z)$ are the lifts of segments joining two branch points that share the endpoint at the middle root, so $\delta_1\cdot\delta_2=\pm1$ and $\{\delta_1,\delta_2\}$ is a basis. By the Picard--Lefschetz formula, the simple loops in $\ell$ around $\pm x_0$ act by the Dehn twists $\gamma\mapsto\gamma+(\gamma\cdot\delta_i)\delta_i$, whose matrices in this basis are $\bigl(\begin{smallmatrix}1&\pm1\\0&1\end{smallmatrix}\bigr)$ and $\bigl(\begin{smallmatrix}1&0\\\mp1&1\end{smallmatrix}\bigr)$. These two matrices generate $SL_2(\Z)$.

(ii) By Theorem~\ref{thm:BH}(ii),(iii), over every point of $U$ the fibres of $\pi_B$ and $\pi_H$ are in bijection with $E[2]\setminus\{O\}$ and $E[3]\setminus\{O\}$, so they have exactly $3$ and $8$ points. Both maps are finite, being quasi-homogeneous with positive weights and $\pi^{-1}(0,0)=\{(0,0)\}$, as a direct check of the formulas in Theorem~\ref{thm:BH} shows. Since the fibre cardinalities equal the degrees, the restrictions are unramified, i.e.\ coverings. Under $E\simeq\C/\Lambda$, $\Lambda\simeq H_1(E,\Z)$, the group $E[n]$ is $\tfrac1n\Lambda/\Lambda\simeq H_1(E,\Z/n)$, so the monodromy on $E[n]$ is the reduction modulo $n$ of the monodromy in (i). Reduction $SL_2(\Z)\to SL_2(\Z/n)$ is surjective. Hence the monodromy groups are the images of $SL_2(\mathbb F_n)$ in the permutations of $\mathbb F_n^2\setminus\{0\}$, $n=2,3$. These actions are faithful, since only the identity fixes every nonzero vector, and transitive, which gives connectedness. Finally $|SL_2(\mathbb F_2)|=6$ and $|SL_2(\mathbb F_3)|=24$.

(iii) The involution $(x,y)\mapsto(-x,-y)$ corresponds to $T\mapsto-T$ by Theorem~\ref{thm:BH}(iii). The quotient fibre is the set of four lines in $\mathbb F_3^2$, on which $SL_2(\mathbb F_3)$ acts through $PSL_2(\mathbb F_3)\simeq A_4$, faithfully.
\end{proof}

\begin{corollary}\label{cor:noA3}
Let $n\ge2$. The spectral curve of $A_3$ over the field $\C(\bar x,\bar y)$ has no point of exact order $n$, and no class $\{\pm T\}$ of such points is defined over $\C(\bar x,\bar y)$. In particular, the spectral two-valued group of $A_3$ has no element $u\ne e$ of order two or three depending rationally on $(\bar x,\bar y)$.
\end{corollary}

\begin{proof}
A point or a class defined over $\C(\bar x,\bar y)$ is regular over a Zariski open set $V\subset U$ and gives a section of the corresponding finite covering over $V$. Since $V$ is the complement of a proper subvariety in the smooth variety $U$, the map $\pi_1(V)\to\pi_1(U)$ is surjective, so the monodromy over $V$ is the image of $SL_2(\Z)$ in Proposition~\ref{prop:monodromy}(i). This image is $SL_2(\Z/n\Z)$, which acts transitively on the vectors of exact order $n$ in $(\Z/n\Z)^2$ and hence on their classes modulo $\pm1$. For $n\ge2$ there are at least two such classes ($3$ for $n=2$, $4$ for $n=3$), so the action has no fixed point and there is no section.
\end{proof}

The ramification of $\pi_B$ and $\pi_H$ is visible directly from their Jacobians:
\[
\det D\pi_B=\tfrac43\,(3y^2-2x),\qquad \det D\pi_H=4\,(x-y^3)^2 .
\]
They vanish exactly on the components of $\disc P_B$ and $\disc P_H$ that occur with multiplicities $2$ and $3$, and the ramification indices $2$ and $3$ of $\pi_B$, $\pi_H$ along these components are the widths of the corresponding cusps (Remark~\ref{rem:modular}). The other components, $2x+y^2=0$ and $27x+5y^3=0$, correspond to the cusps of width $1$, along which $\pi_B$ and $\pi_H$ are unramified.

In particular, the eight sheets of $\pi_H$ are permuted by a group isomorphic to the binary tetrahedral group $SL_2(\mathbb F_3)$, and the four sheets of its quotient by the tetrahedral group $A_4$. This is the monodromy of the coverings of $\C^2$ that are given by the flat coordinates. It should not be confused with the monodromy of the Frobenius structure itself, i.e.\ with the Coxeter groups $B_3$ and $H_3$.

\subsection{Rational torsion of the polynomial potentials}
The monodromy computation gives a complete answer to the question which points of finite order of the spectral curve are defined over the field of rational functions of the flat coordinates.

\begin{theorem}\label{thm:rationaltorsion}
Let $F=\frac12(t^1)^2t^3+\frac12t^1(t^2)^2+f(t^2,t^3)$ define a three-dimensional quasi-homogeneous Frobenius manifold whose structure constants are analytic at $t=0$ and whose flat coordinates have real positive degrees, not all equal (equivalently, $0<d<1$), and let $f$ be not at most cubic. By~\cite[Appendix~A]{Dubrovin1996}, $f$ is then a polynomial. Let $N\ge2$.
\begin{enumerate}
\item[\textup{(i)}] Over the complement of the discriminant, the monodromy of the spectral curves on $H_1(E,\Z)$ is $SL_2(\Z)$ for $A_3$, and a conjugate of $\Gamma_0(2)$, respectively of $\Gamma_1(3)$, for $B_3$, respectively $H_3$.
\item[\textup{(ii)}] The spectral curve has a point of exact order $N$ defined over $\C(x,y)$ if and only if $f=f_B$ and $N=2$, or $f=f_H$ and $N=3$. The points defined over $\C(x,y)$ are then $T_B$, respectively $\pm T_H$.
\end{enumerate}
In particular, no three-dimensional polynomial Frobenius manifold has a spectral curve with a rational point of order $N\ge4$, or with a rational point of order two and one of order three.
\end{theorem}

\begin{proof}
Under these assumptions, Dubrovin's classification~\cite[Appendix~A]{Dubrovin1996} (see also~\cite{Hertling2002} for arbitrary dimension) shows that, up to equivalence of Frobenius manifolds~\cite[Definition~1.3]{Dubrovin1996}, these being (A.7)--(A.9) of~\cite{Dubrovin1996},, $f$ is $f_A$, $f_B$ or $f_H$. By~\cite[Lecture~1, (1.59)]{Dubrovin1996}, any equivalence is a composition of the rescaling $t^3\mapsto c^2t^3$, $F\mapsto c^2F$ and a linear $\eta$-orthogonal transformation of the flat coordinates. It therefore acts linearly on the flat coordinates and does not change the field $\C(x,y)$, the monodromy group up to conjugation, or the existence of points of finite order defined over $\C(x,y)$.

(i) For $A_3$ this is Proposition~\ref{prop:monodromy}(i). By Theorem~\ref{thm:BH}, the family of spectral curves of $B_3$ over $U_B=\C^2\setminus\{\disc P_B=0\}$ is the pull-back of the $A_3$ family by the covering $\pi_B\colon U_B\to U$, and $\pi_B^{-1}(U)=U_B$ because $\pi_B^*(\disc P_A)=\disc P_B$. Hence its monodromy group is the image in $SL_2(\Z)$ of the stabiliser in $\pi_1(U)$ of a sheet. By Proposition~\ref{prop:monodromy}(ii), $\pi_1(U)$ acts on the sheets through the reduction $\rho\colon\pi_1(U)\to SL_2(\Z)\to SL_2(\mathbb F_2)$, and the sheet of $T_B$ corresponds to a nonzero vector $v\in\mathbb F_2^2$. Since $\rho$ is surjective onto $SL_2(\Z)$, the image of the stabiliser is the stabiliser of $v$ in $SL_2(\Z)$, which for $v=(1,0)^T$ is $\Gamma_0(2)$. In the same way the monodromy of $H_3$ is the stabiliser of a nonzero vector of $\mathbb F_3^2$, which for $v=(1,0)^T$ is $\Gamma_1(3)$.

(ii) As in the proof of Corollary~\ref{cor:noA3}, a point of exact order $N$ defined over $\C(x,y)$ gives a vector of exact order $N$ in $(\Z/N\Z)^2$ fixed by the reduction modulo $N$ of the monodromy group, and conversely a fixed vector gives a section of the corresponding covering, i.e.\ a point defined over $\C(x,y)$. For $A_3$ there is none by Corollary~\ref{cor:noA3}. For $B_3$: since $-1\in\Gamma_0(2)$ and $-v\ne v$ for $v$ of order $N\ge3$, only $N=2$ is possible; modulo $2$, $\Gamma_0(2)$ consists of the upper triangular matrices, whose only common fixed nonzero vector is $(1,0)^T$, the class of $T_B$. For $H_3$: let $v$ be fixed of exact order $N$. If a prime $p\ne3$ divides $N$, then $(N/p)v$ is a fixed vector of order $p$; but $\Gamma_1(3)\supset\Gamma(3)$, and $\Gamma(3)$ maps onto $SL_2(\Z/p\Z)$, because $SL_2(\Z)\to SL_2(\Z/3p\Z)\simeq SL_2(\Z/3\Z)\times SL_2(\Z/p\Z)$ is surjective; so it acts transitively on the nonzero vectors of $\mathbb F_p^2$, a contradiction. Hence $N=3^j$. If $j\ge2$, then $(N/9)v$ is a fixed vector $(v_1,v_2)$ of order $9$; the elements $\bigl(\begin{smallmatrix}1&1\\0&1\end{smallmatrix}\bigr)$ and $\bigl(\begin{smallmatrix}1&0\\3&1\end{smallmatrix}\bigr)$ of $\Gamma_1(3)$ give $v_2\equiv0$ and $3v_1\equiv0\pmod 9$, so the order of $v$ is at most $3$, a contradiction. Thus $N=3$, and modulo $3$ the group $\Gamma_1(3)$ consists of the matrices $\bigl(\begin{smallmatrix}1&b\\0&1\end{smallmatrix}\bigr)$, whose fixed nonzero vectors are $\pm(1,0)^T$, the classes of $\pm T_H$. The last statement follows.
\end{proof}

\begin{remark}\label{rem:coxeter}
Theorem~\ref{thm:rationaltorsion} explains why the levels stop at three, and it relates the levels to the Coxeter numbers. For a quasi-homogeneous potential with charge $d$, the degrees of the flat coordinates are $\deg x=1-d/2$, $\deg y=1-d$; for the Coxeter potentials $d=1-2/h$, so that
\[
\frac{\deg x}{\deg y}=\frac{h+2}4 .
\]
If $(x,y)$ are, up to a triangular change, free generators of weights $a\le b$ of a ring of modular forms $M_*(\Gamma)$, then $b/a=(h+2)/4$, that is,
\[
h=\frac{4b}{a}-2 .
\]
For $SL_2(\Z)$, $\Gamma_0(2)$, $\Gamma_1(3)$, with weights $(4,6)$, $(2,4)$, $(1,3)$, this gives $h=4,6,10$, the Coxeter numbers of $A_3$, $B_3$, $H_3$. The other groups $\Gamma_0(N)$, $\Gamma_1(N)$ with a free ring of modular forms give nothing new. For $\Gamma_0(N)$ the ring is free only for $N=1,2,4$~\cite{KimLi2013}, and for $\Gamma_0(4)$ the weights are $(2,2)$. For $\Gamma_1(4)$ the dimension formula~\cite[\S3.6]{DiamondShurman} gives $\dim M_k=\lfloor k/2\rfloor+1$, so the ring is free on generators of weights $(1,2)$. For $N\ge5$ the group $\Gamma_1(N)$ has at least four regular cusps, so $\dim M_1(\Gamma_1(N))\ge2$, and a free ring would have $a=b=1$. Thus the remaining values are $h=2$, which is not the Coxeter number of an irreducible group of rank three, and $h=6$ for $\Gamma_1(4)$. The latter is excluded by Theorem~\ref{thm:rationaltorsion}: the spectral curve of $B_3$ has no rational point of order four.
\end{remark}

\subsection{Isogenies of marked spectral curves and polynomial transformations of flat coordinates}\label{subsec:isogenies}
The maps $\pi_B$ and $\pi_H$ forget the marked point without changing the spectral curve. In contrast, the marked element of a spectral two-valued group gives rise to a new spectral curve by a cyclic isogeny. We work throughout on the complement of the spectral discriminant and use the normal forms of Theorem~\ref{thm:level}.

Let $E$ be an elliptic curve, $q\colon E\to G=E/\{\pm1\}$ the quotient map, and $T$ a point of exact order $\ell\in\{2,3\}$. Put $C=\langle T\rangle$ and let $\varphi\colon E\to E'=E/C$ be the quotient isogeny. Since $\varphi(-P)=-\varphi(P)$, it induces a rational map $\bar\varphi\colon G\to G'=E'/\{\pm1\}$ of degree $\ell$. This is a homomorphism of two-valued groups: for $u=q(P)$ and $v=q(Q)$,
\[
\bar\varphi(u*v)=\bigl[q'(\varphi(P)+\varphi(Q)),\,q'(\varphi(P)-\varphi(Q))\bigr]=\bar\varphi(u)*\bar\varphi(v),
\]
where the map is applied to both entries of the unordered pair, with multiplicities. Its kernel, the inverse image of the unit, is $q(C)=\{e,q(T)\}$. Thus the two distinct two-element subgroups of Proposition~\ref{prop:twoelement} are realised as kernels of rational homomorphisms of degrees two and three, respectively.

\begin{theorem}\label{thm:isogeny}
Let $E_B(x,y)$ and $E_H(x,y)$ be the spectral curves of the potentials $B_3$ and $H_3$, with distinguished points $T_B$ and $T_H$. The quotient isogenies with kernels $\langle T_B\rangle$ and $\langle T_H\rangle$ preserve the invariant differential in the target normalisations below. Their target curves, marked by the kernel of the dual isogeny (with a choice of generator in the order-three case), are the spectral curves of the same respective potentials at the points
\begin{align}
\mathcal T_B(x,y)&=\bigl(4y^2-4x,\,-2y\bigr),\label{eq:TBmap}\\
\mathcal T_H(x,y)&=\Bigl(\frac{i}{\sqrt3}\Bigl(9x-\frac{22}3y^3\Bigr),\,i\sqrt3\,y\Bigr).\label{eq:THmap}
\end{align}
These polynomial automorphisms preserve the nonsingular loci and satisfy
\begin{equation}\label{eq:Tsquares}
\mathcal T_B^2(x,y)=(16x,4y),\qquad\mathcal T_H^2(x,y)=(-27x,-3y).
\end{equation}
After passing to the moduli of elliptic curves with a cyclic subgroup (forgetting the differential), they induce the Atkin--Lehner involutions $w_2$ and $w_3$, respectively.
\end{theorem}

\begin{proof}
\emph{The case $B_3$.} Put $\xi=\lambda+y$, $a_2=-4y$, $a_4=3y^2-2x$. Then
\[
E_B\colon w^2=\xi(\xi^2+a_2\xi+a_4),\qquad T_B=(0,0).
\]
The normalised quotient isogeny of degree two is given by
\begin{equation}\label{eq:isoB}
u=\xi+a_2+\frac{a_4}{\xi},\qquad w'=w\Bigl(1-\frac{a_4}{\xi^2}\Bigr).
\end{equation}
Indeed, substitution yields $(w')^2=u\bigl(u^2-2a_2u+a_2^2-4a_4\bigr)$. The rational map extends to the smooth projective curves, sends the point at infinity to the point at infinity, and has kernel $\{O,T_B\}$. It preserves the differential, since $du/w'=d\xi/w$. The two remaining nonzero points of order two, whose coordinates satisfy $\xi^2+a_2\xi+a_4=0$, map to $(0,0)$; thus this point generates the kernel of the dual isogeny. Writing the target in the $B_3$ normal form gives
\[
-4y'=-2a_2=8y,\qquad 3(y')^2-2x'=a_2^2-4a_4=4y^2+8x .
\]
Hence $y'=-2y$ and $x'=4y^2-4x$.

\emph{The case $H_3$.} Put $z=\lambda+y^2$ and $L=x-y^3$. Then
\[
E_H\colon w^2=P(z):=z^3-(2yz+L)^2,\qquad T_H=(0,iL).
\]
The normalised quotient by $\{O,\pm T_H\}$ is given by
\begin{equation}\label{eq:isoH}
v=z-\frac{8yL}{z}-\frac{4L^2}{z^2},\qquad w'=w\,\frac{dv}{dz}.
\end{equation}
The formula for $v$ follows by summing the differences $z(P+S)-z(S)$ over $S=\pm T_H$ in V\'elu's formula~\cite{Velu1971}. It can also be verified directly: the identity
\[
P(z)\Bigl(\frac{dv}{dz}\Bigr)^2=v^3-4y^2v^2+36yLv+27L^2-128y^3L
\]
shows that the target has the equation given by the right-hand side. On the nonsingular locus $L\ne0$; the rational map extends to the smooth projective curves, preserves the origin, has degree three and kernel $\{O,\pm T_H\}$. The equality $dv/w'=dz/w$ proves the normalisation.

To locate the dual kernel, note that the $3$-division polynomial in the $z$-coordinate is
\[
\psi_3(z)=z\bigl(3z^3-16y^2z^2-24yLz-12L^2\bigr).
\]
For every root of its cubic factor,
\[
v=z-\frac{8yL}{z}-\frac{4L^2}{z^2}=\frac{16}3y^2 .
\]
Thus the nonzero points of the dual kernel have this $v$-coordinate. Translate it to zero by setting $z'=v-16y^2/3$. Choose the positive real square root $\sqrt3$ and put
\[
y'=i\sqrt3\,y,\qquad L'=\frac{i}{\sqrt3}\Bigl(9L+\frac{32}3y^3\Bigr).
\]
Expansion gives precisely $(w')^2=(z')^3-(2y'z'+L')^2$. The point $(0,iL')$ generates the dual kernel; the other choice gives the simultaneous sign change $(x',y')\mapsto(-x',-y')$. Since $L'=x'-(y')^3$, we obtain $x'=\frac{i}{\sqrt3}\bigl(9x-\frac{22}3y^3\bigr)$.

The formulas~\eqref{eq:Tsquares} for the squares follow by substitution. They are scalings with respect to the modular weights: $(4,2)$ with scaling parameter $2$ for $B_3$, and $(3,1)$ with scaling parameter $-3$ for $H_3$. In particular the maps are polynomial automorphisms. More precisely, let $d=2$ for $B_3$ and $d=3$ for $H_3$. The second normalised quotient has kernel the image of $E[d]$ under the first. Its target is $E(\mathcal T^2(p))$, which is identified with $E(p)$ by the inverse of the coordinate scaling with parameter $d$ for $B_3$ and $-d$ for $H_3$. The composition of the two quotients has kernel $E[d]$ and preserves the differential. The dual isogeny is obtained from the second quotient by the scaling back to $E(p)$, with the sign chosen so that the composite is $[d]$; this follows also from the uniqueness of the quotient by $E[d]$, since the differential of $[d]$ is multiplication by $d$. The quotient curves are nonsingular, so the maps preserve the nonsingular loci; the square identities also give this for their inverses. On the moduli of cyclic subgroups they send $(E,C)$ to $(E/C,E[\ell]/C)$, which is exactly the modular interpretation of $w_\ell$~\cite{DiamondShurman}.
\end{proof}

\begin{remark}[Explicit homomorphisms of two-valued groups]
In the reciprocal coordinates $s=1/\xi$ for $B_3$ and $s=1/z$ for $H_3$, the source and target units are zero and the distinguished elements are at infinity. The induced homomorphisms are, respectively,
\[
s\longmapsto\frac{s}{1+a_2s+a_4s^2},\qquad s\longmapsto\frac{s}{1-\frac{16}3y^2s-8yLs^2-4L^2s^3}.
\]
Their degrees are two and three, although the inverse image of the unit in each case consists of two distinct elements. The degree-three map has a double zero at infinity; this reflects the passage from the two points $\pm T_H$ to one element of the two-valued group.
\end{remark}

\begin{remark}[Discriminant and modular interpretation]\label{rem:ALdisc}
The two transformations interchange the two irreducible components of the respective discriminants. For $B_3$,
\[
\bigl(3(y')^2-2x',\ 2x'+(y')^2\bigr)=\bigl(4(2x+y^2),\ 4(3y^2-2x)\bigr).
\]
For $H_3$,
\[
x'-(y')^3=\frac{i}{3\sqrt3}\,(27x+5y^3),\qquad 27x'+5(y')^3=\frac{243\,i}{\sqrt3}\,(x-y^3).
\]
This is the interchange of the cusps of widths $1$ and $\ell$ (Remark~\ref{rem:modular}); the multiplicities of the two factors in the discriminant need not be preserved. In the $H_3$ case the canonical operation is on the cyclic subgroup, not on a specified generator of the dual kernel; the above choice lifts it to the plane of flat coordinates. These transformations concern the spectral data and are not asserted to preserve the Frobenius metric or multiplication.
\end{remark}

\subsection{A double cover of the \texorpdfstring{$H_3$}{H3} spectral curve, Kummer surfaces and periodic correspondences}\label{subsec:Kummer}
The theory of two-valued groups gives a constructive passage from the one-dimensional spectral two-valued group of $H_3$ to a two-dimensional two-valued group on a Kummer surface~\cite{BuchstaberDragovic2018}. We show that, after a choice of a Weierstrass point, this passage combines both two-element laws of Proposition~\ref{prop:twoelement}, those of $B_3$ and $H_3$, in a single finite two-valued subgroup. It also gives compatible periodic algebraic correspondences in the sense of~\cite{BuchstaberVeselov1996}.

We work on the nonsingular locus and use the notation of the proof of Theorem~\ref{thm:isogeny}: $z=\lambda+y^2$, $L=x-y^3\ne0$, and
\[
E_H\colon w^2=z^3-(2yz+L)^2,\qquad T_H=(0,iL).
\]
Consider the curve and the map
\[
\Gamma_H\colon Y^2=X^6-(2yX^2+L)^2,\qquad\pi\colon\Gamma_H\to E_H,\quad(X,Y)\mapsto(X^2,Y).
\]
The discriminant of the sextic in $X$ is $64L^8(27L+32y^3)^2$, and $27L+32y^3=27x+5y^3$. Hence on the nonsingular locus $\Gamma_H$ is a smooth curve of genus two, and $\pi$ is a double cover ramified exactly at $P_\pm$ (defined below), that is, over $\pm T_H$; the two points at infinity $\infty_\pm$ of $\Gamma_H$ map to the point at infinity $O$ of $E_H$. Put
\[
P_\pm=(0,\pm iL)\in\Gamma_H,\qquad \mathrm{Jac}=\mathrm{Jac}(\Gamma_H),\qquad U=[P_+-P_-]\in\mathrm{Jac},
\]
where square brackets denote divisor classes. Then $\pi(P_\pm)=\pm T_H$.

\begin{lemma}\label{lem:U}
$U=\pi^*T_H$, and $U$ has exact order three.
\end{lemma}

\begin{proof}
Near $P_+$ the function $X$ is a local parameter and $z=X^2$, so $\pi^*(T_H)=2P_+$; near infinity $z/w=X^2/Y=\pm1/X+O(X^{-3})$, so $\pi^*(O)=\infty_++\infty_-$. The hyperelliptic fibres $P_++P_-$ and $\infty_++\infty_-$ are linearly equivalent. Hence $\pi^*[T_H-O]=[2P_+-P_+-P_-]=U$. Since $\pi$ is ramified, $\pi^*\colon E_H\to\mathrm{Jac}$ is injective (indeed $\pi_*\pi^*=[2]$ and $T_H$ has odd order), so $U$ has exact order three.
\end{proof}

For an abelian variety $A$ write $\bar a$ for the class of $a\in A$ in $A/\{\pm1\}$, with the two-valued multiplication $\bar a*\bar b=[\overline{a+b},\overline{a-b}]$. Set $G_H=E_H/\{\pm1\}$ and $K_H=\mathrm{Jac}/\{\pm1\}$, the Kummer surface. The maps induced by $\pi^*$ and $\pi_*$ are homomorphisms of two-valued groups $i\colon G_H\to K_H$ and $r\colon K_H\to G_H$. Since $\pi_*\pi^*=[2]_{E_H}$, the composition $r\circ i$ is the doubling map of $G_H$, characterised intrinsically by $u*u=[e,r(i(u))]$. In particular, $r$ and $i$ restrict to mutually inverse isomorphisms of the two-element subgroups $\{e,\bar U\}$ and $\{e,\bar T_H\}$, because $2T_H=-T_H$.

\begin{theorem}\label{thm:Kummer}
Choose a Weierstrass point $W$ of $\Gamma_H$ and put
\[
D_W=[P_+-W]\in\mathrm{Jac},\qquad T_W=\pi(W)\in E_H .
\]
Then $D_W$ and $T_H-T_W$ have exact order six, and
\begin{equation}\label{eq:DW}
2D_W=U,\qquad\pi_*D_W=T_H-T_W,\qquad\pi_*(3D_W)=T_W .
\end{equation}
The homomorphism $r$ restricts to an isomorphism of four-element two-valued groups
\begin{equation}\label{eq:Kummeriso}
\langle D_W\rangle/\{\pm1\}\ \xrightarrow{\ \simeq\ }\ \langle T_H-T_W\rangle/\{\pm1\},
\end{equation}
which preserves both two-element subgroups, with the laws of $B_3$ and of $H_3$.
\end{theorem}

\begin{proof}
The hyperelliptic fibres $P_++P_-$ and $2W$ are linearly equivalent, hence $2D_W=[P_+-P_-]=U$ and $6D_W=0$. Each Weierstrass point has the form $(X_0,0)$ with $X_0^2$ a root of $z^3-(2yz+L)^2$, so $T_W=(X_0^2,0)$ is a point of exact order two of $E_H$. By pushforward of divisors, $\pi_*D_W=T_H-T_W$. This point has exact order six: its double is $2T_H=-T_H$ and its triple is $-T_W=T_W$. Therefore $D_W$ has exact order six as well, and $\pi_*(3D_W)=3(T_H-T_W)=T_W$. The pushforward maps $\langle D_W\rangle$ isomorphically onto $\langle T_H-T_W\rangle$ and commutes with $-1$; passing to the quotients gives~\eqref{eq:Kummeriso} and the statement about the subgroups.
\end{proof}

Write $\delta=\bar D_W$, $\tau=\overline{2D_W}=\bar U$ and $\varepsilon=\overline{3D_W}$. The subgroup $\{e,\delta,\tau,\varepsilon\}$ has the multiplication table
\[
\begin{array}{c|cccc}
* & e & \delta & \tau & \varepsilon\\\hline
e & [e,e] & [\delta,\delta] & [\tau,\tau] & [\varepsilon,\varepsilon]\\
\delta & [\delta,\delta] & [e,\tau] & [\delta,\varepsilon] & [\tau,\tau]\\
\tau & [\tau,\tau] & [\delta,\varepsilon] & [e,\tau] & [\delta,\delta]\\
\varepsilon & [\varepsilon,\varepsilon] & [\tau,\tau] & [\delta,\delta] & [e,e]
\end{array}
\]
In particular $\varepsilon*\varepsilon=[e,e]$ and $\tau*\tau=[e,\tau]$: these are the two two-element laws of Proposition~\ref{prop:twoelement}, realised by $B_3$ and $H_3$. The abstract two-valued group is the classical coset group $C_6/\{\pm1\}$ of the cyclic group of order six (see~\cite{BVG2022}). The content of Theorem~\ref{thm:Kummer} is its compatible realisation on the elliptic curve and on the Kummer surface of the spectral geometry.

\paragraph{Dependence on the marking} The element $\tau=\bar U$ is determined by the marked spectral two-valued group alone; replacing $T_H$ by $-T_H$ does not change it. The element $\delta$ requires the additional choice of $W$. Consequently the four-element subgroup is defined fibrewise, or over the parameter space with a chosen Weierstrass point, but not canonically over the $(x,y)$-plane of $H_3$. For $A_3$ there is no element of order two or three defined over $\C(\bar x,\bar y)$ (Corollary~\ref{cor:noA3}). The construction is therefore specific to the marked data; it does not exclude analogous constructions on individual unmarked curves after auxiliary choices.

\paragraph{Periodic algebraic correspondences} For an element $a$ of a commutative two-valued group define the operator $\mathcal L_af(u)=f(v_1)+f(v_2)$, where $u*a=[v_1,v_2]$. For rational functions the identities below hold on the common domain of definition; on a finite orbit they are identities of linear operators. For coset two-valued groups $A/\{\pm1\}$ one has $\mathcal L_a\mathcal L_b=\mathcal L_c+\mathcal L_d$ if $a*b=[c,d]$, and $\mathcal L_e=2I$~\cite{BuchstaberVeselov1996}. The table gives
\[
\mathcal L_\delta^2=2I+\mathcal L_\tau,\qquad\mathcal L_\tau^2=2I+\mathcal L_\tau .
\]

\begin{corollary}\label{cor:Kummerperiodic}
The two-valued correspondence $u\mapsto u*\delta$ on the Kummer surface $K_H$ satisfies
\begin{equation}\label{eq:Kummerperiodic}
(\mathcal L_\delta^2-I)(\mathcal L_\delta^2-4I)=0 .
\end{equation}
It is compatible with its elliptic counterpart: $\mathcal L_\delta r^*=r^*\mathcal L_{r(\delta)}$ on rational functions on $G_H$. The same holds for $\tau$ and $\varepsilon$.
\end{corollary}

\begin{proof}
Substituting $\mathcal L_\tau=\mathcal L_\delta^2-2I$ into $\mathcal L_\tau^2=2I+\mathcal L_\tau$ gives $\mathcal L_\delta^4-5\mathcal L_\delta^2+4I=0$, which is~\eqref{eq:Kummerperiodic}. For the compatibility, $(\mathcal L_\delta r^*f)(\bar u)=f(\overline{\pi_*u+\pi_*D_W})+f(\overline{\pi_*u-\pi_*D_W})=(\mathcal L_{r(\delta)}f)(r(\bar u))$, with multiplicities.
\end{proof}

On a generic orbit $\{\overline{Z+jD_W}\colon 0\le j<6\}$ the six points are distinct, and $\mathcal L_\delta$ acts as the sum of the forward and backward cyclic shifts. Its eigenvalues are $2\cos(2\pi k/6)$, $0\le k<6$, that is, $2,1,-1,-2,-1,1$, so~\eqref{eq:Kummerperiodic} is the minimal polynomial on such an orbit. This concerns the translations of order six on $\mathrm{Jac}$ and the induced two-valued correspondence; individual choices of branches need not have period six. The operator identities follow from two-valued associativity, as in~\cite{BuchstaberVeselov1996}; they are not identities for the transfer matrices of~\cite{BuPhD}.

\paragraph{Relation to integrable billiards} In~\cite{BuchstaberDragovic2018}, for confocal quadrics in three-dimensional space, a two-valued law on the family of lines tangent to two fixed quadrics of the family is defined through double reflection configurations of billiard lines; it is a billiard analogue of the two-valued group on the Kummer variety of the associated genus-two curve, the generalised Cayley curve. In their setting one of the six branch points of this curve is at infinity. Similarly, sending the chosen Weierstrass point $W$ to infinity by a projective change of the coordinate $X$ brings $\Gamma_H$ to a quintic model $Y^2=(\text{quintic})$, and in the Abel map with base point $W$ the point $P_+$ is sent to $D_W$. Points of finite order and periodic correspondences are not considered in~\cite{BuchstaberDragovic2018}. The construction above provides, for the curves $\Gamma_H$, a translation of order six on the Jacobian whose double and triple have orders three and two, and under the pushforward these orders and the corresponding finite two-valued laws are retained on the spectral two-valued group of $H_3$. We do not identify $\Gamma_H$ with a generalised Cayley curve of a specific billiard, and we make no assertion about real billiard trajectories, which require separate reality and caustic conditions (cf.~\cite{DragovicRadnovic2006}).

\begin{remark}
Torsion points of order six on genus-two curves embedded in their Jacobians with a Weierstrass base point have been studied before (see, e.g.,~\cite{BoxallGrant2000}). We do not claim novelty for their existence in general, for the abstract multiplication table, or for the elementary operator identities. The point here is the explicit realisation, by the double cover constructed from the marked spectral curve of $H_3$, of a finite two-valued subgroup that contains both two-element laws and is preserved by the pushforward, together with the induced compatible correspondences.
\end{remark}

\subsection{Degenerations along the discriminant}

\begin{proposition}\label{prop:degenerations}
Let $p$ be a point of a three-dimensional Frobenius manifold at which the spectral cubic $P_p$ has a multiple root.
\begin{enumerate}
\item[\textup{(i)}] If $P_p(\lambda)=(\lambda-r)^2(\lambda-t)$ with $r\ne t$, put
\[
\lambda(u)=t+(r-t)\Bigl(\frac{1+u}{1-u}\Bigr)^2,\qquad C=u+u^{-1}.
\]
Then $X(u)*X(v)=[X(uv),X(u/v)]$ for $X(u)=1/\lambda(u)$; that is, the spectral two-valued group is the coset two-valued group of the multiplicative group, $\C^*/\{u\sim u^{-1}\}$. Moreover,
\[
\lambda=\frac{rC+2r-4t}{C-2},\qquad X=\frac{C-2}{rC+2r-4t},
\]
so the spectral two-valued group is M\"obius equivalent, by a change fixing the unit ($C=2\leftrightarrow X=0$), to the Cayley cubic $C_1^2+C_2^2+C_3^2-C_1C_2C_3=4$. The point $X^*=1/r$, at which the product $X^**X^*$ is not defined (the base point of the correspondence $B_{k(p)}=0$), corresponds to $C=\infty$.
\item[\textup{(ii)}] If $P_p(\lambda)=(\lambda-r)^3$, put $\lambda(u)=r+u^{-2}$ and $S=u^2$. Then $X(u)*X(v)=[X(u+v),X(u-v)]$. In the coordinate $S=X/(1-rX)$ the spectral two-valued group is the additive two-valued group $B_0(S_1,S_2,S_3)=\sigma_1^2-4\sigma_2=0$, whose two values of $S_1*S_2$ are $(\sqrt{S_1}\pm\sqrt{S_2})^2$.
\end{enumerate}
\end{proposition}

\begin{proof}
(i) Put $\alpha=\sqrt{r-t}$. The map $(\lambda,w)\mapsto u=\dfrac{w-\alpha(\lambda-r)}{w+\alpha(\lambda-r)}$ identifies the nonsingular points of the nodal curve $w^2=(\lambda-r)^2(\lambda-t)$ with $\C^*$. It sends the point at infinity to $u=1$ and the negation $w\mapsto-w$ to $u\mapsto u^{-1}$, and the group law becomes multiplication. Solving for $\lambda$ gives $\sqrt{\lambda-t}=\alpha(1+u)/(1-u)$, i.e.\ the stated $\lambda(u)$. The two-valued law of the quotient is therefore $[q(uv),q(u/v)]$, and one checks directly that $B_{k(p)}(X(u),X(v),X(uv))=0$. Since $\lambda(u)$ is invariant under $u\mapsto u^{-1}$, it is a function of $C$, and the formula for $\lambda(C)$ follows by substitution. In the coordinate $C$ the outputs are $uv+(uv)^{-1}$ and $u/v+v/u$, whose sum is $C_1C_2$ and whose product is $C_1^2+C_2^2-4$, as in Theorem~\ref{thm:Cayley}. Finally, $\lambda=r$ only in the limit $u\to0$ or $u\to\infty$, i.e.\ $C\to\infty$.
(ii) The map $(\lambda,w)\mapsto u=(\lambda-r)/w$ identifies the nonsingular points of $w^2=(\lambda-r)^3$ with the additive group, with inverse $\lambda=r+u^{-2}$, $w=u^{-3}$. Hence the two-valued law is $[q(u+v),q(u-v)]$. Since $S=u^2=1/(\lambda-r)=X/(1-rX)$, the two values are $S_3=(u\pm v)^2=(\sqrt{S_1}\pm\sqrt{S_2})^2$, which is $B_0=0$.
\end{proof}

On the $A_3$ manifold the discriminant $27x^2=32y^3$ consists of nodal points away from the origin and of the cuspidal point at the origin, where $k=0$ and $B_{k}=B_0$ in the coordinate $X$ itself. Thus the Cayley cubic, which in Section~\ref{sec:trig} arises as the trigonometric degeneration of the Baxter--Belavin invariant, is precisely the spectral two-valued group of the Frobenius manifold at the nodal points of its discriminant, and the additive two-valued group $B_0$ is the spectral two-valued group at the cuspidal point.

\section{The Baxter--Belavin \texorpdfstring{$R$}{R}-matrix and its scalar invariant}\label{sec:BB}

\subsection{The Baxter--Belavin $R$-matrix}
Let $p$ be a point of a three-dimensional Frobenius manifold with $\Delta_p=\disc P_p\ne0$. The change $\xi=\lambda-b/3$, $\eta=2w$ brings the spectral curve $E_p\colon w^2=P_p(\lambda)$ to the Weierstrass form $\eta^2=4\xi^3-g_2\xi-g_3$ with
\[
g_2=4\Bigl(\frac{b^2}3+2a\Bigr),\qquad g_3=4\Bigl(\frac{2b^3}{27}+\frac{2ab}3+c\Bigr),\qquad j(E_p)=\frac{256\,(b^2+6a)^3}{\Delta_p}.
\]
Choose locally a uniformisation of $E_p$ with normalised periods $1,\tau$, $\operatorname{Im}\tau>0$. Let $\vartheta(z)$ be the odd Jacobi theta function of the lattice $\Z+\tau\Z$ and let $\wp(z)=\wp_\tau(z)$ be the Weierstrass function of the lattice $\Z+\tau\Z$. Put
\[
\phi(z,u)=\frac{\vartheta'(0)\,\vartheta(z+u)}{\vartheta(z)\,\vartheta(u)} .
\]
It satisfies $\phi(z,u)\phi(-z,u)=\wp(u)-\wp(z)$.

Let $N\ge2$, let $Q=\operatorname{diag}(1,\omega,\dots,\omega^{N-1})$, $\omega=e^{2\pi i/N}$, and let $\Lambda$ be the cyclic shift $\Lambda e_j=e_{j+1}$ (indices mod $N$), so that $Q\Lambda=\omega\Lambda Q$ and $Q^N=\Lambda^N=I$. For $0\le r,s\le N-1$ put $T_{r,s}=e^{-\pi irs/N}Q^r\Lambda^s$. The $N$-dimensional Baxter--Belavin $R$-matrix~\cite{Baxter1972,Belavin1981} is, in the form used in~\cite{LOZ2015},
\begin{equation}\label{eq:BB}
R^\hbar(z)=\sum_{r,s=0}^{N-1}e^{2\pi isz/N}\,\phi\Bigl(z,\ \hbar+\frac{r+s\tau}N\Bigr)\,T_{r,s}\otimes T_{r,s}^{-1}.
\end{equation}
The case relevant for the tangent algebras is $N=3=\dim A_p$, but nothing in this section depends on it.
It satisfies the QYBE $R^\hbar_{12}(z_1-z_2)R^\hbar_{13}(z_1-z_3)R^\hbar_{23}(z_2-z_3)=R^\hbar_{23}(z_2-z_3)R^\hbar_{13}(z_1-z_3)R^\hbar_{12}(z_1-z_2)$ and the unitarity relation
\begin{equation}\label{eq:unitarity}
R^\hbar_{12}(z)\,R^\hbar_{21}(-z)=N^2\bigl(\wp(N\hbar)-\wp(z)\bigr)\,I_{N^2},\qquad R_{21}=PR_{12}P,
\end{equation}
where $P$ is the flip; see~\cite{Belavin1981,LOZ2015} for these properties (with the normalisation~\eqref{eq:BB} the constant in~\eqref{eq:unitarity} is $N^2$). In particular $R^\hbar(z)$ is invertible for generic $z$. For $N=3$, a choice of linear isomorphism $A_p\simeq\C^3$ transports~\eqref{eq:BB} to $A_p\otimes A_p$; no compatibility of this identification with the multiplication of $A_p$ is assumed. Thus the $R$-matrix~\eqref{eq:BB} is attached to the spectral curve $E_p$, and not to the multiplication of $A_p$.

\subsection{The invariant}
Define the meromorphic function
\begin{equation}\label{eq:J}
\mathcal J^\hbar(z)=\frac{\tr\bigl(R^\hbar_{12}(z)R^\hbar_{21}(-z)\bigr)}{\tr R^\hbar(z)\,\tr R^\hbar(-z)} .
\end{equation}

\begin{lemma}\label{lem:J}
$\tr R^\hbar(z)=N^2\,\phi(z,\hbar)$, and
\[
\mathcal J^\hbar(z)=\frac{\wp(N\hbar)-\wp(z)}{\wp(\hbar)-\wp(z)} .
\]
\end{lemma}

\begin{proof}
Since $\tr(Q^r\Lambda^s)=0$ unless $r\equiv s\equiv0\pmod N$, only the term $r=s=0$ contributes to $\tr R^\hbar(z)=\sum e^{2\pi isz/N}\phi(\cdots)\tr T_{r,s}\tr T^{-1}_{r,s}$, which gives $N^2\phi(z,\hbar)$. By~\eqref{eq:unitarity} the numerator of~\eqref{eq:J} is $N^4(\wp(N\hbar)-\wp(z))$, and the denominator is $N^4\,\phi(z,\hbar)\phi(-z,\hbar)=N^4(\wp(\hbar)-\wp(z))$.
\end{proof}

Assume that $\wp(\hbar)$ and $\wp(N\hbar)$ are finite and distinct, i.e.\ $\hbar\notin L_\tau$, $N\hbar\notin L_\tau$ and $N\hbar\not\equiv\pm\hbar\pmod{L_\tau}$, where $L_\tau=\Z+\tau\Z$. Equivalently, $\hbar$ is not a point of order dividing $N-1$, $N$ or $N+1$ on $\C/L_\tau$; for $N=3$ this means $\hbar\notin E[3]\cup E[4]$. Put $A=\wp(N\hbar)$, $B=\wp(\hbar)$ and
\[
m(x)=\frac{A-x}{B-x},\qquad m^{-1}(X)=\frac{BX-A}{X-1}.
\]
Then $\mathcal J^\hbar=m\circ\wp$.

\begin{theorem}\label{thm:BB}
Let $E_p$ be nonsingular and let $\hbar$ be as above.
\begin{enumerate}
\item[\textup{(i)}] $\mathcal J^\hbar$ is an even elliptic function of degree two with period lattice $\Z+\tau\Z$, and $\mathcal J^\hbar(z)=\mathcal J^\hbar(z')$ if and only if $z'=\pm z$ modulo the lattice. Hence $\mathcal J^\hbar$ is a coordinate on $E_p/\{\pm1\}\simeq\PP^1$, in which the unit is $X=1$.
\item[\textup{(ii)}] \textup{(Two-valued addition theorem.)} Let $F(\xi_1,\xi_2,\xi_3)=(\xi_1\xi_2+\xi_2\xi_3+\xi_3\xi_1+g_2/4)^2-(\xi_1+\xi_2+\xi_3)(4\xi_1\xi_2\xi_3-g_3)$ be the addition polynomial of $\wp$, with $g_2,g_3$ the invariants of the lattice $\Z+\tau\Z$~\cite{BGR2024,BVG2022}, and put
\[
F^\hbar(X,Y,Z)=(X-1)^2(Y-1)^2(Z-1)^2\,F\bigl(m^{-1}(X),m^{-1}(Y),m^{-1}(Z)\bigr).
\]
Then $F^\hbar$ is a symmetric polynomial of degree at most two in each variable, and
\[
F^\hbar\bigl(\mathcal J^\hbar(u),\mathcal J^\hbar(v),\mathcal J^\hbar(u\pm v)\bigr)=0 .
\]
Thus $X\star Y=[\mathcal J^\hbar(u+v),\mathcal J^\hbar(u-v)]$ for $X=\mathcal J^\hbar(u)$, $Y=\mathcal J^\hbar(v)$ is an associative two-valued group law on $\PP^1$, isomorphic to that of $E_p/\{\pm1\}$.
\item[\textup{(iii)}] The four branch values of $\mathcal J^\hbar$ are $1$ and $m(e_1),m(e_2),m(e_3)$, where $e_i$ are the roots of $4\xi^3-g_2\xi-g_3$. They are the images of the elements of order two, and if $\kappa$ is their cross-ratio, then
\[
j(E_p)=256\,\frac{(1-\kappa+\kappa^2)^3}{\kappa^2(1-\kappa)^2}.
\]
\item[\textup{(iv)}] $\mathcal J^\hbar$ is unchanged if $R^\hbar(z)$ is replaced by $c(z)\,(g\otimes g)R^\hbar(z)(g\otimes g)^{-1}$ with a constant $g\in GL_N(\C)$ and a meromorphic scalar function $c(z)\not\equiv0$. A rescaling $z\mapsto\kappa_0z$ of the spectral parameter replaces the period lattice by a homothetic one. Hence Baxter--Belavin families attached to spectral curves with different $j$-invariants are not related by such transformations.
\end{enumerate}
\end{theorem}

\begin{proof}
(i) By Lemma~\ref{lem:J}, $\mathcal J^\hbar=m\circ\wp$ with $m$ a M\"obius transformation, since $A\ne B$. Hence $\mathcal J^\hbar$ has the same periods, parity, degree and fibres as $\wp$, which realises the quotient by $z\mapsto-z$. At $z=0$, $\wp=\infty$ and $\mathcal J^\hbar=1$.
(ii) Clearing the denominators $X-1$, $Y-1$, $Z-1$ in the triquadratic symmetric polynomial $F$ gives a triquadratic symmetric polynomial. The identity follows from the classical relation $F(\wp(u),\wp(v),\wp(u\pm v))=0$. Associativity and the isomorphism with $E_p/\{\pm1\}$ follow because $m$ is a bijection of $\PP^1$ that intertwines the two laws.
(iii) The branch values of $\wp$ are $\infty$ and $e_1,e_2,e_3$, the values at the points of order two; their images under $m$ are $1$ and $m(e_i)$. By Proposition~\ref{prop:torsion} these correspond to the elements of order two. The cross-ratio is invariant under M\"obius transformations, and the formula for $j$ in terms of the Legendre parameter is classical.
(iv) Conjugation by $g\otimes g$ preserves the traces in~\eqref{eq:J} and commutes with the flip. The factor $c(z)c(-z)$ cancels between numerator and denominator. Under $z\mapsto\kappa_0z$ the function $\mathcal J^\hbar(\kappa_0z)$ has period lattice $\kappa_0^{-1}(\Z+\tau\Z)$, which has the same $j$-invariant. By (iii) the $j$-invariant is determined by $\mathcal J^\hbar$.
\end{proof}

\subsection{Comparison with the rational solutions}

\begin{proposition}\label{prop:Jrational}
Let $\cA$ be a unital algebra of dimension $n$ and $R=R_{\alpha,\beta}$ the operator~\eqref{eq:Rop}, with $(\beta U-\alpha V)(\beta V-\alpha U)\ne0$. Then
\[
\tr R(U,V)=n(\beta U-\alpha V),\qquad \frac{\tr\bigl(R_{12}(U,V)R_{21}(V,U)\bigr)}{\tr R(U,V)\,\tr R(V,U)}=1 .
\]
\end{proposition}

\begin{proof}
Choose a basis $e_1=1,e_2,\dots,e_n$. The map $\xi\otimes\eta\mapsto1\otimes\xi\eta$ sends $e_i\otimes e_j$ to $e_1\otimes e_ie_j$; its diagonal coefficient is $1$ if $i=1$ and $0$ otherwise, so its trace is $n$. The same holds for $\xi\otimes\eta\mapsto\xi\eta\otimes1$, and $\tr\tau=n$. Hence $\tr R(U,V)=n(\alpha+\beta)(U-V)-n(\alpha U-\beta V)=n(\beta U-\alpha V)$. By algebraic unitarity, $\tr(R_{12}(U,V)R_{21}(V,U))=n^2(\alpha U-\beta V)(\alpha V-\beta U)$. Since $\alpha V-\beta U=-(\beta U-\alpha V)$ and $\alpha U-\beta V=-(\beta V-\alpha U)$, the quotient equals $1$.
\end{proof}

Thus the invariant~\eqref{eq:J}, which recovers the spectral two-valued group from the Baxter--Belavin solution, is trivial on the rational solutions of~\cite{BuPhD}. This is consistent with the fact that the latter are gauge equivalent on the semisimple locus and do not retain the modulus of the spectral curve.

\subsection{Points of finite order of the parameter \texorpdfstring{$\hbar$}{hbar}}
The function $\phi$ has the quasi-periodicity $\phi(z,u+1)=\phi(z,u)$, $\phi(z,u+\tau)=e^{-2\pi iz}\phi(z,u)$, and near $u=0$
\[
\phi(z,u)=\frac1u+E_1(z)+O(u),\qquad E_1(z)=\frac{\vartheta'(z)}{\vartheta(z)} .
\]

\begin{proposition}\label{prop:torsionhbar}
\begin{enumerate}
\item[\textup{(i)}] For all $\hbar$ and $z$,
\[
R^{\hbar+1/N}(z)=(Q^{-1}\otimes1)\,R^\hbar(z)\,(1\otimes Q),\qquad R^{\hbar+\tau/N}(z)=e^{-2\pi iz/N}\,(1\otimes\Lambda)\,R^\hbar(z)\,(\Lambda^{-1}\otimes1).
\]
\item[\textup{(ii)}] Let $T=(a+b\tau)/N$ be a point of order dividing $N$ on $\C/(\Z+\tau\Z)$, and put $G_1=(1\otimes\Lambda^b)(Q^{-a}\otimes1)$, $G_2=(1\otimes Q^a)(\Lambda^{-b}\otimes1)$. Then
\[
R^{T+\varepsilon}(z)=e^{-2\pi ibz/N}\,G_1\Bigl(\frac1\varepsilon\,I_{N^2}+r(z)+O(\varepsilon)\Bigr)G_2,\qquad \varepsilon\to0,
\]
where
\[
r(z)=E_1(z)\,I_{N^2}+\sum_{(r,s)\ne(0,0)}e^{2\pi isz/N}\,\phi\Bigl(z,\frac{r+s\tau}N\Bigr)\,T_{r,s}\otimes T_{r,s}^{-1}
\]
is the classical elliptic $r$-matrix of Belavin--Drinfeld, which satisfies the classical Yang--Baxter equation~\cite{BelavinDrinfeld1982}.
\item[\textup{(iii)}] In particular, $R^\hbar(z)$ has a simple pole at $\hbar=T$, and the renormalised limit
\[
\lim_{\varepsilon\to0}\varepsilon\,R^{T+\varepsilon}(z)=e^{-2\pi ibz/N}\,G_1G_2=e^{-2\pi ibz/N}\,(Q^{-a}\Lambda^{-b})\otimes(\Lambda^bQ^a)
\]
is a scalar function times a constant invertible matrix proportional to $T_{a,b}^{-1}\otimes T_{a,b}$.
\end{enumerate}
\end{proposition}

\begin{proof}
(i) Replacing $\hbar$ by $\hbar+1/N$ shifts the index $r$ by one. Using $\phi(z,u+1)=\phi(z,u)$ and $T_{r-1,s}=e^{\pi is/N}Q^{-1}T_{r,s}$, $T_{r-1,s}^{-1}=e^{-\pi is/N}T_{r,s}^{-1}Q$, every term $T_{r,s}\otimes T_{r,s}^{-1}$ is replaced by $(Q^{-1}\otimes1)(T_{r,s}\otimes T_{r,s}^{-1})(1\otimes Q)$. Replacing $\hbar$ by $\hbar+\tau/N$ shifts $s$ by one; the term with $s=N$ is brought back to $s=0$ by $\phi(z,u+\tau)=e^{-2\pi iz}\phi(z,u)$, which together with $e^{2\pi isz/N}$ produces the common factor $e^{-2\pi iz/N}$, and $T_{r,s-1}=e^{\pi ir/N}T_{r,s}\Lambda^{-1}$, $T_{r,s-1}^{-1}=e^{-\pi ir/N}\Lambda T_{r,s}^{-1}$. (ii) Apply (i) $a$ times and then $b$ times to $R^{\varepsilon}$. In $R^\varepsilon(z)$ only the term $(r,s)=(0,0)$ is singular at $\varepsilon=0$, and $T_{0,0}=I$, which gives the expansion with the stated $r(z)$. (iii) follows from (ii), since $\Lambda^bQ^a$ is proportional to $T_{a,b}$.
\end{proof}

Thus the singularity of $R^\hbar$ at a point of finite order of $\hbar$ carries no new information: after the constant twists $G_1$, $G_2$ it is the quasi-classical expansion of $R^\hbar$ at $\hbar=0$. The leading term of the renormalised $R$-matrix is a constant matrix, which satisfies the Yang--Baxter equation trivially. The first nontrivial term is the classical elliptic $r$-matrix. For $N=3$ and the spectral curve of $H_3$, the limit $\hbar\to T_H$ along the marked point of order three is therefore equivalent to the quasi-classical limit. At the level of the scalar invariant, the corresponding limits are described in Theorem~\ref{thm:Jtorsion} below.

\subsection{The scalar invariant at the distinguished torsion points}\label{subsec:Jtorsion}
The exceptional values of the parameter $\hbar$ excluded in Theorem~\ref{thm:BB} have a particular significance for the marked spectral two-valued groups of $B_3$ and $H_3$. We show that both marked elements can be placed at infinity by a suitable limit of the scalar invariant of the same Baxter--Belavin family with $N=3$.

Fix a nonsingular spectral curve $E=\C/L_\tau$, $L_\tau=\Z+\tau\Z$, and use the local uniformisation and the normalisations of Section~\ref{sec:BB}. By Lemma~\ref{lem:J}, for generic $\hbar$,
\[
\mathcal J^\hbar(z)=\frac{\wp(3\hbar)-\wp(z)}{\wp(\hbar)-\wp(z)} .
\]
Consequently the exact identity
\begin{equation}\label{eq:Jnorm}
\frac{\mathcal J^\hbar(z)-1}{\wp(3\hbar)-\wp(\hbar)}=\frac1{\wp(\hbar)-\wp(z)}
\end{equation}
provides a common normalisation for the two different types of degeneration.

\begin{theorem}\label{thm:Jtorsion}
Let $T\ne O$ be a point of exact order two or three of $E$, and use a local additive parameter $\hbar=T+\varepsilon$ on its universal covering. Put
\[
X_T(z)=\frac1{\wp(T)-\wp(z)} .
\]
\begin{enumerate}
\item[\textup{(i)}] If $T$ has order two, then $\mathcal J^T(z)\equiv1$ as a meromorphic function, and
\begin{equation}\label{eq:Jorder2}
\lim_{\varepsilon\to0}\frac{\mathcal J^{T+\varepsilon}(z)-1}{\varepsilon^2}=4\wp''(T)\,X_T(z).
\end{equation}
\item[\textup{(ii)}] If $T$ has order three, then
\begin{equation}\label{eq:Jorder3}
\lim_{\varepsilon\to0}\varepsilon^2\,\mathcal J^{T+\varepsilon}(z)=\frac19\,X_T(z).
\end{equation}
\item[\textup{(iii)}] In either case the normalised invariant in~\eqref{eq:Jnorm} tends to $X_T$. This is a coordinate on $G=E/\{\pm1\}$ in which the unit is zero and the marked element $q(T)$ is infinity. The two-valued law in this coordinate is the specialisation of the universal law~\eqref{eq:B} associated with the spectral cubic translated so that its marked point has spectral coordinate zero, followed, if necessary, by the nonzero coordinate scaling described below.
\end{enumerate}
The limits are identities of meromorphic functions of $z$, locally uniform away from the poles of the limiting functions.
\end{theorem}

\begin{proof}
If $2T=O$, then $3T=T$ on $E$ and $\wp(T+s)=\wp(T-s)$. Since $\wp'(T)=0$, Taylor expansion gives
\[
\wp(3T+3\varepsilon)-\wp(T+\varepsilon)=4\wp''(T)\varepsilon^2+O(\varepsilon^4).
\]
Moreover $\wp''(T)\ne0$: if $e_T=\wp(T)$, then $\wp''(T)=6e_T^2-g_2/2$ is half the derivative of the Weierstrass cubic at a simple root. Now (i) follows from~\eqref{eq:Jnorm}. If $3T=O$, the Laurent expansion at the origin gives
\[
\wp(3T+3\varepsilon)=\frac1{9\varepsilon^2}+O(\varepsilon^2),\qquad\wp(T+\varepsilon)\to\wp(T).
\]
This proves (ii). Finally~\eqref{eq:Jnorm} gives the common limit in (iii). The function $X_T$ is a M\"obius transformation of $\wp$, hence a coordinate of the quotient, with $X_T(O)=0$ and $X_T(T)=\infty$. The assertion about the group law follows by translation and scaling, as explained below.
\end{proof}

\paragraph{Relation to the polynomial spectral coordinates} In an arbitrary three-dimensional Frobenius manifold, translating the spectral coordinate gives $\mu=\lambda-b/3$. Under a uniformisation with periods $1,\tau$, there is a nonzero constant $c$ with $\mu=c^2\wp(z)$ and $w=c^3\wp'(z)/2$. In particular, if $\lambda_T$ denotes the coordinate of the marked point, then
\begin{equation}\label{eq:XTlambda}
X_T(z)=-\frac{c^2}{\lambda-\lambda_T} .
\end{equation}
For the distinguished points of $B_3$ and $H_3$ we have, respectively,
\[
\frac1{\lambda-\lambda_T}=\frac1{\lambda+y},\qquad\frac1{\lambda-\lambda_T}=\frac1{\lambda+y^2}.
\]
These are exactly the reciprocals of the translated coordinates in Theorem~\ref{thm:level}. In terms of the original coordinate $X=1/\lambda$, the common limit is therefore a scalar multiple of $X/(1-\lambda_TX)$. This makes the relation between the two-valued law in Theorem~\ref{thm:BB} and the universal law~\eqref{eq:B} explicit, including the dependence on the choice of invariant differential.

\paragraph{Intrinsic identities for the marked law} The reciprocal coordinate $s=1/(\lambda-\lambda_T)$ has unit zero and marked element at infinity. In the notation of Section~\ref{sec:prelim}, the translated cubic of $B_3$ has $s_3=0$, so $k_6=0$; the homogeneous version of $\Psi_{2,k}$ vanishes at infinity, as required for an element of order two. For $H_3$, put $L=x-y^3$. The translated cubic is $z^3-4y^2z^2-4yLz-L^2$, hence $s_1=4y^2$, $s_2=-4yL$, $s_3=L^2$. Therefore
\[
k_8=s_2^2-4s_1s_3=0,\qquad k_6=4L^2\ne0 .
\]
The homogeneous version of $\Psi_{3,k}$ vanishes at infinity, whereas that of $\Psi_{2,k}$ does not. Thus the limits in (i) and (ii) realise the two distinct marked laws of Proposition~\ref{prop:twoelement}, not merely two coordinates on an unmarked curve. Here the homogeneous equations describe nonzero torsion elements on the nonsingular spectral curves.

\begin{remark}
The distinction between the two cases is not a degeneration of the elliptic curve: throughout this argument the curve is fixed and nonsingular, and it is the parameter $\hbar$ of the $R$-matrix that approaches a torsion point. In the order-two case the unnormalised invariant becomes constant; in the order-three case it has a second-order pole for generic $z$. The common normalisation is a normalisation of the scalar invariant, not a scalar renormalisation of the $R$-matrix itself, which would cancel in $\mathcal J^\hbar$; at the level of the matrix, the behaviour at a point of order three is described by Proposition~\ref{prop:torsionhbar}. The distinguished points are selected by the Frobenius potentials; the calculation does not assert that the $R$-matrix alone canonically selects one of the torsion points. The problem of a direct matrix-level relation to the Frobenius multiplication remains open.
\end{remark}

\subsection{Isogenies and Fourier transformations of Baxter--Belavin \texorpdfstring{$R$}{R}-matrices}\label{subsec:Fourier}
The isogenies of marked spectral curves constructed in Section~\ref{subsec:isogenies} admit a description at the level of the coefficients of the elliptic $R$-matrices, not only at the level of their scalar invariants. The case of $H_3$ is particularly distinguished: the order of the marked point equals the dimension $N=3$ of the underlying vector space. The following construction uses the Kronecker function in the normalisation of~\eqref{eq:BB} (see~\cite{LOZ2015}) and the classical distribution principle for elliptic functions. It is also related to the reduction of genus-two hyperelliptic functions to elliptic functions studied in~\cite{AyanoBuchstaber2022}.

\paragraph{The cyclic isogeny and the Kronecker function} Write $L_\tau=\Z+\tau\Z$, $E_\tau=\C/L_\tau$, and choose a local basis of periods adapted to a point $T$ of exact order $m$, so that $T=1/m$ modulo $L_\tau$. The quotient by $\langle T\rangle$ is $\C/(m^{-1}\Z+\tau\Z)$, identified with $E_{m\tau}$ by multiplication by $m$. Thus the quotient isogeny and its dual are represented by
\[
\varphi\colon E_\tau\to E_{m\tau},\ z\mapsto mz,\qquad\widehat\varphi\colon E_{m\tau}\to E_\tau,\ z'\mapsto z'.
\]
Their composites are multiplication by $m$. The choice of periods is local; the formulas below are written in this adapted basis, not in an arbitrary global trivialisation. In the differential-preserving algebraic coordinates of Section~\ref{subsec:isogenies} the target period lattice is enlarged by $T$; the factor $m$ in the displayed isogeny arises from renormalising the first target period to one.

Let $\phi_\tau$ denote the function $\phi$ of Section~\ref{sec:BB} for the lattice $L_\tau$. It has the quasi-periodicities
\begin{align*}
\phi_\tau(z+1,u)&=\phi_\tau(z,u),& \phi_\tau(z+\tau,u)&=e^{-2\pi iu}\phi_\tau(z,u),\\
\phi_\tau(z,u+1)&=\phi_\tau(z,u),& \phi_\tau(z,u+\tau)&=e^{-2\pi iz}\phi_\tau(z,u).
\end{align*}

\begin{lemma}[Cyclic distribution identity]\label{lem:distribution}
For every positive integer $m$,
\begin{equation}\label{eq:distribution}
\sum_{k=0}^{m-1}\phi_\tau\Bigl(z+\frac km,u\Bigr)=m\,\phi_{m\tau}(mz,u).
\end{equation}
\end{lemma}

\begin{proof}
For generic $u$, both sides have simple poles on $m^{-1}\Z+\tau\Z$ with the same principal parts: at zero the residue of each side is one, and the other residues follow by quasi-periodicity. Both sides are periodic under $z\mapsto z+1/m$ and acquire the multiplier $e^{-2\pi iu}$ under $z\mapsto z+\tau$. Their difference is entire. Its Fourier expansion in $e^{2\pi imz}$ shows that a nonzero coefficient at frequency $n\in\Z$ would require $e^{2\pi inm\tau}=e^{-2\pi iu}$, which is impossible for generic $u$. The difference is therefore zero, and meromorphic continuation proves the identity.
\end{proof}

\paragraph{Transformation of the coefficients} In the notation of~\eqref{eq:BB} put
\[
C^{\tau,\hbar}_{r,s}(z)=e^{2\pi isz/N}\phi_\tau\Bigl(z,\hbar+\frac{r+s\tau}N\Bigr),\qquad W_{r,s}=T_{r,s}\otimes T_{r,s}^{-1},\qquad R^\hbar_{\tau,N}(z)=\sum_{r,s=0}^{N-1}C^{\tau,\hbar}_{r,s}(z)\,W_{r,s}.
\]
The same finite Heisenberg basis is used for $\tau$ and $m\tau$. For an integer $a$, let $[a]_N$ be its representative in $\{0,\dots,N-1\}$.

\begin{theorem}[Cyclic isogeny formula]\label{thm:cyclicisogeny}
For $N\ge2$, $m\ge2$ and $0\le r,s<N$,
\begin{equation}\label{eq:cyclicisogeny}
C^{m\tau,\hbar}_{r,s}(mz)=\frac1m\sum_{k=0}^{m-1}e^{-2\pi isk/N}\,C^{\tau,\hbar}_{r,[ms]_N}\Bigl(z+\frac km\Bigr).
\end{equation}
This identity is meromorphic in $z$ and $\hbar$. It relates the $R$-matrices on the source and target of the cyclic isogeny, with $\hbar$ fixed in their respective normalised coordinates.
\end{theorem}

\begin{proof}
Apply~\eqref{eq:distribution} with $u=\hbar+(r+ms\tau)/N$. Write $ms=Nl+t$ with $t=[ms]_N$. The left-hand side of~\eqref{eq:cyclicisogeny} is
\[
\frac{e^{2\pi imsz/N}}m\sum_{k=0}^{m-1}\phi_\tau\Bigl(z+\frac km,\ \hbar+\frac{r+t\tau}N+l\tau\Bigr).
\]
By quasi-periodicity in the second argument, the summand equals $e^{-2\pi i(l+t/N)(z+k/m)}C^{\tau,\hbar}_{r,t}(z+k/m)$. Since $l+t/N=ms/N$, the prefactor cancels its $z$-dependent exponential and leaves the character $e^{-2\pi isk/N}$.
\end{proof}

The theorem is a relation between two known solutions of the QYBE. It does not assert that a sum of arbitrary solutions is again a solution, or that the isogeny induces a gauge equivalence. If the target deformation parameter is chosen to be $m\hbar$, formula~\eqref{eq:cyclicisogeny} uses the source coefficients at $m\hbar$ as well; it does not relate the source at $\hbar$ to the target at $m\hbar$ without an additional argument.

\paragraph{The potentials $B_3$ and $H_3$} On the complement of the spectral discriminant, the isogenies associated with $T_B$ and $T_H$ have degrees $2$ and $3$. By Theorem~\ref{thm:isogeny}, their target curves are $E_B(\mathcal T_B(p))$ and $E_H(\mathcal T_H(p))$. In the local adapted period bases, these are represented by $E_{2\tau}$ and $E_{3\tau}$. In both cases take $N=3$ and $\omega=e^{2\pi i/3}$. For $B_3$, equation~\eqref{eq:cyclicisogeny} gives
\[
C^{2\tau,\hbar}_{r,s}(2z)=\frac12\Bigl(C^{\tau,\hbar}_{r,[2s]_3}(z)+\omega^{-s}C^{\tau,\hbar}_{r,[2s]_3}(z+1/2)\Bigr),
\]
and the index map $s\mapsto[2s]_3$ is a permutation of the three indices. For $H_3$ the situation is different: $[3s]_3=0$ for every $s$.

\begin{corollary}[Fourier formula for $H_3$]\label{cor:FourierH}
The nine coefficients of the $R$-matrix on the quotient curve of the marked spectral curve of $H_3$ are reconstructed from the three coefficient functions $C^{\tau,\hbar}_{r,0}$ of the source matrix by
\begin{equation}\label{eq:FourierH}
C^{3\tau,\hbar}_{r,s}(3z)=\frac13\sum_{k=0}^{2}\omega^{-sk}\,C^{\tau,\hbar}_{r,0}(z+k/3).
\end{equation}
In particular, for each fixed $r$, the correspondence is the discrete Fourier transform of the values at $z$, $z+T$, $z-T$, where $T=1/3$. Its inverse is
\[
C^{\tau,\hbar}_{r,0}(z+k/3)=\sum_{s=0}^2\omega^{sk}\,C^{3\tau,\hbar}_{r,s}(3z),\qquad k=0,1,2.
\]
\end{corollary}

The inverse follows from the orthogonality of the three characters of $\Z/3\Z$. More generally, if $d=\gcd(m,N)$, the right-hand side of~\eqref{eq:cyclicisogeny} uses only $N^2/d$ different coefficient functions of the source matrix. Thus $H_3$ exhibits a compatibility between the level structure of the spectral curve and the Heisenberg indices of the three-dimensional Baxter--Belavin solution.

There is also a direct matrix form of~\eqref{eq:FourierH}. Define the projection
\[
\mathcal P_0(M)=\frac13\sum_{a=0}^2(Q^a\otimes I)\,M\,(Q^{-a}\otimes I).
\]
It selects the terms with $s=0$ in~\eqref{eq:BB}, since $Q^aT_{r,s}Q^{-a}=\omega^{as}T_{r,s}$. Using $W_{r,s}=(I\otimes\Lambda^{-s})W_{r,0}(\Lambda^s\otimes I)$, we deduce
\begin{equation}\label{eq:FourierHmatrix}
R^\hbar_{3\tau,3}(3z)=\frac13\sum_{s,k=0}^2\omega^{-sk}\,(I\otimes\Lambda^{-s})\,\mathcal P_0\bigl(R^\hbar_{\tau,3}(z+k/3)\bigr)\,(\Lambda^s\otimes I).
\end{equation}
This identity is a matrix-level counterpart of the cyclic distribution identity. It makes explicit how the full target matrix is obtained from the diagonal part of the source matrix in the chosen Heisenberg basis. It is not a conjugation formula.

\paragraph{Relation to the scalar invariant and the genus-two reduction} For $T=1/3$ the classical Weierstrass distribution formula and its derivative are
\begin{align}
9\wp_{3\tau}(3z)&=\wp_\tau(z)+\wp_\tau(z+T)+\wp_\tau(z-T)-2\wp_\tau(T),\label{eq:wpdist}\\
27\wp'_{3\tau}(3z)&=\wp'_\tau(z)+\wp'_\tau(z+T)+\wp'_\tau(z-T).\label{eq:wpdistd}
\end{align}
In~\eqref{eq:wpdist} both sides are elliptic for $\frac13\Z+\tau\Z$ with the same double poles and principal parts; the additive constant is fixed by the Laurent expansion at zero, where both sides have zero constant term. Differentiation gives~\eqref{eq:wpdistd}.

Let $\mathcal J^\hbar_\tau$ be the scalar invariant~\eqref{eq:J} with $N=3$, and set $A=\wp_\tau(3\hbar)$, $B=\wp_\tau(\hbar)$. For generic $\hbar$ these numbers are finite and distinct, and Lemma~\ref{lem:J} gives
\[
\wp_\tau(z)=\frac{B\,\mathcal J^\hbar_\tau(z)-A}{\mathcal J^\hbar_\tau(z)-1},\qquad\wp'_\tau(z)=\frac{(A-B)\,\partial_z\mathcal J^\hbar_\tau(z)}{(\mathcal J^\hbar_\tau(z)-1)^2}.
\]
Thus both the functions of the source curve and those of the target curve in~\eqref{eq:wpdist}--\eqref{eq:wpdistd} are rationally expressible in terms of the scalar invariant of the source $R$-matrix, its derivative and its translates by $\pm T$. The constants are evaluated in the chosen normalised period coordinates.

This observation connects the construction with~\cite[Theorem~5.9 and Remark~5.12]{AyanoBuchstaber2022}, where the fundamental hyperelliptic functions of a genus-two curve with two elliptic quotients are expressed through the Weierstrass functions of those quotients and their derivatives. For a smooth genus-two curve with elliptic factors $E_\tau$ and $E_{3\tau}$ to which the normal forms of~\cite{AyanoBuchstaber2022} apply, one can combine those formulas, after matching the normal forms and differentials, with~\eqref{eq:wpdist}--\eqref{eq:wpdistd}. The resulting expressions on the product of the elliptic factors use two independent Abelian variables $u,v$, and only functions of $E_\tau$ evaluated at $u$ and at $v,v+T,v-T$ (the second normalised elliptic argument is $3v$). In particular, this supplies a method of expressing the pullbacks of the Kummer coordinates through the scalar $R$-matrix invariant and its derivatives. The explicit genus-two formulas and their applications to integrable hierarchies are left for a separate investigation.

\begin{remark}
The scalar distribution identities are classical. The point here is their coefficient-level specialisation to the canonical cyclic isogenies of the marked spectral curves of the Dubrovin potentials. Equations~\eqref{eq:FourierH} and~\eqref{eq:FourierHmatrix} depend on a local choice of torsion-adapted periods and of the Heisenberg basis. They do not establish a direct construction of the elliptic $R$-matrix from Frobenius multiplication, nor a homomorphism of Yang--Baxter algebras.
\end{remark}

\section{Trigonometric degeneration and the Cayley cubic}\label{sec:trig}

In this section $N=3$. Let $\operatorname{Im}\tau\to+\infty$ with $\hbar$ fixed and generic. Then $\phi(z,u)\to\pi(\cot\pi z+\cot\pi u)$ for fixed $u$. For $u=\hbar+(r+s\tau)/3$ with $0<s<3$, the leading exponential term gives
\[
e^{2\pi isz/3}\,\phi\Bigl(z,\hbar+\frac{r+s\tau}3\Bigr)\ \longrightarrow\ \frac{\pi\,e^{\pi i(2s/3-1)z}}{\sin\pi z}\qquad(s=1,2),
\]
while for $s=0$ the coefficient tends to $\pi\cot\pi z+\pi\cot\pi(\hbar+r/3)$. The limiting matrix $R^\hbar_{\mathrm{tr}}(z)$ satisfies the QYBE, as a locally uniform limit of solutions. Since $\wp(z)\to\pi^2\sin^{-2}\pi z-\pi^2/3$, its unitarity relation is
\[
R^\hbar_{\mathrm{tr};12}(z)\,R^\hbar_{\mathrm{tr};21}(-z)=9\pi^2\bigl(\sin^{-2}3\pi\hbar-\sin^{-2}\pi z\bigr)I_9 .
\]
The denominator of~\eqref{eq:J} has a nonzero limit, so taking the invariant commutes with the degeneration:
\begin{equation}\label{eq:Jtrig}
\mathcal J_{\mathrm{tr}}(z)=\lim_{\operatorname{Im}\tau\to\infty}\mathcal J^\hbar(z)=\frac{\sin^{-2}3\pi\hbar-\sin^{-2}\pi z}{\sin^{-2}\pi\hbar-\sin^{-2}\pi z} .
\end{equation}

Put $t=e^{2\pi iz}$, $X=t+t^{-1}$, $H=2\cos2\pi\hbar$ and $K=H^3-3H=2\cos6\pi\hbar$. Since $\sin^2\pi z=(2-X)/4$ and $2-K=(2-H)(H+1)^2$, \eqref{eq:Jtrig} becomes
\begin{equation}\label{eq:JX}
\mathcal J_{\mathrm{tr}}=\frac{K-X}{(H+1)^2(H-X)},\qquad X=\frac{H(H+1)^2\mathcal J_{\mathrm{tr}}-H^3+3H}{(H+1)^2\mathcal J_{\mathrm{tr}}-1}.
\end{equation}
Assume $H\notin\{-2,-1,0,2\}$, so that the constants are finite and the M\"obius change~\eqref{eq:JX} is invertible; the unit $\mathcal J_{\mathrm{tr}}=1$ corresponds to $X=2$.

\begin{theorem}\label{thm:Cayley}
In the coordinate $X=t+t^{-1}$ of~\eqref{eq:JX}, the two-valued law induced by the limiting invariant is
\[
X\star Y=[Z_+,Z_-],\qquad X^2+Y^2+Z_\pm^2-XYZ_\pm=4,
\]
that is, the two values of $X\star Y$ are the roots in $Z$ of the Cayley cubic
\begin{equation}\label{eq:Cayley}
X^2+Y^2+Z^2-XYZ=4 .
\end{equation}
This is the two-valued group law of $\C^*/\{t\sim t^{-1}\}$.
\end{theorem}

\begin{proof}
For $X=t+t^{-1}$ and $Y=s+s^{-1}$ the two outputs are $Z_+=ts+(ts)^{-1}$ and $Z_-=t/s+s/t$. Their sum is $XY$ and their product is $X^2+Y^2-4$, which is~\eqref{eq:Cayley}.
\end{proof}

\begin{remark}
By Proposition~\ref{prop:degenerations}(i), the law~\eqref{eq:Cayley} is also the spectral two-valued law of the Frobenius manifold at the nodal points of its discriminant. At the level of two-valued groups, the trigonometric degeneration of the Baxter--Belavin solution therefore corresponds to approaching the discriminant of the Frobenius manifold.
\end{remark}

\begin{remark}
The Cayley cubic~\eqref{eq:Cayley} is the classical four-nodal cubic surface. By the Fricke trace identity $\tr(ABA^{-1}B^{-1})=x^2+y^2+z^2-xyz-2$ for $A,B\in SL_2(\C)$ with $x=\tr A$, $y=\tr B$, $z=\tr AB$~\cite{Goldman2009}, it is the locus of pairs with $\tr[A,B]=2$. In particular, it contains the traces of commuting diagonal pairs $A=\operatorname{diag}(t,t^{-1})$, $B=\operatorname{diag}(s,s^{-1})$, which is the parametrisation used in the proof. The degeneration of the addition polynomial is understood on the smooth group locus of the nodal cubic, or as the closure of its graph; we do not claim that the whole compactified limiting correspondence is a group law at the boundary.
\end{remark}

\section{Open questions}\label{sec:open}

Some of the questions raised by the results above are answered in this paper. The general $n$-torsion is described in Proposition~\ref{prop:ntorsion}. Why the levels stop at three is explained by Theorem~\ref{thm:rationaltorsion} and Remark~\ref{rem:coxeter}. The polynomial case of the classification question is Theorem~\ref{thm:rationaltorsion}(ii). The behaviour of the Baxter--Belavin $R$-matrix at a point of finite order of $\hbar$ is Proposition~\ref{prop:torsionhbar}. The following questions remain open.

\begin{enumerate}
\item The finite two-valued subgroups $G[n]$ of Proposition~\ref{prop:ntorsion} and the cyclic subgroups $(\Z/n\Z)/\{\pm1\}$ are given by polynomials in $k$ (the unit $e$ being added separately, and, for even $n$, the elements of order two being contained in $G[n]$). How are they related to the $n$-valued groups of~\cite{B2006,BK2026}? Is there an intrinsic description of the two-valued powers $u^{[m]}$ in terms of $B_k$ alone, as a two-valued analogue of the Chebyshev polynomials?
\item Theorem~\ref{thm:rationaltorsion} uses Dubrovin's classification of polynomial solutions. Can the classification be recovered intrinsically from marked spectral two-valued groups, together with the conservation laws governing their dependence on the point~\cite{BuPhD}? Here one has to distinguish a rational coordinate of the class $\{T,-T\}$ from the rationality of the point $T$ itself. Concretely, a point of order two with spectral coordinate $\lambda=r(x,y)$, $r\in\C(x,y)$, exists if and only if
\[
r^3-f_{xxx}r^2-2f_{xxy}r-f_{xyy}=0,
\]
(for points of order two $w=0$, so the class and the point coincide), and a class $\{T,-T\}$ of points of order three with rational spectral coordinate $r(x,y)$ exists if and only if, by Proposition~\ref{prop:DS}(ii) and the WDVV equation,
\[
3r^4-4f_{xxx}r^3-12f_{xxy}r^2-12f_{xyy}r-4f_{yyy}=0 .
\]
The point $T$ itself is then defined over $\C(x,y)$ if and only if, in addition, $P(r)$ is a square in $\C(x,y)$; for $H_3$ this holds, since $P_H(-y^2)=-(x-y^3)^2$. Together with the WDVV equation $f_{xxy}^2-f_{xxx}f_{xyy}=f_{yyy}$, these are additional differential constraints on the potential $f$. Which non-polynomial quasi-homogeneous solutions of WDVV (algebraic, or of Chazy type) admit a rational solution $r$, and do the algebraic three-dimensional Frobenius manifolds correspond to higher level structures on the spectral curve?
\item Is there a direct relation between elliptic $R$-matrices on the spectral curve and the Frobenius multiplication? By Proposition~\ref{prop:Jrational} and Theorem~\ref{thm:BB}(iv), no identification $A_p\simeq\C^3$ makes the Baxter--Belavin $R$-matrix with fixed $\hbar$ and $\tau$ gauge equivalent to the rational solutions~\eqref{eq:Rop}. Is there a degeneration ($\operatorname{Im}\tau\to\infty$ together with $\hbar\to0$) that does, or a converse associativity criterion for elliptic $R$-matrices analogous to the one for~\eqref{eq:Rop}?
\item The Fourier formula of Corollary~\ref{cor:FourierH} and the distribution identities~\eqref{eq:wpdist}--\eqref{eq:wpdistd} suggest explicit formulas for the hyperelliptic functions of genus-two curves with elliptic factors $E_\tau$ and $E_{3\tau}$ in terms of the scalar invariant of the Baxter--Belavin $R$-matrix, in the spirit of~\cite{AyanoBuchstaber2022}. What are these formulas, and what are their applications to integrable hierarchies?
\item By Proposition~\ref{prop:torsionhbar}, the marked point $T_H$ of $H_3$, taken as the parameter $\hbar$, leads to the classical elliptic $r$-matrix. Does this $r$-matrix, restricted to the spectral curves of $H_3$, have a meaning for the Frobenius structure, for instance in the Hamiltonian structures of the WDVV equations?
\end{enumerate}

\section*{Acknowledgements}
This work was supported by the Russian Science Foundation under grant no.~25-11-00081, https://rscf.ru/en/project/25-11-00081/.

\section*{Use of AI tools}
In preparing this paper the author used the AI assistants Claude (Anthropic, model Claude Opus~5.5) and ChatGPT (OpenAI). They were used for editing the text and for symbolic and numerical verification of the formulas; all results were checked by the author, who is responsible for the content.

\end{document}